\documentclass[11pt,a4paper]{article}
\usepackage[margin=2.5cm]{geometry}
\usepackage[T1]{fontenc}
\usepackage{lmodern}
\usepackage{amsmath,amssymb,graphicx,xcolor,xurl}
\usepackage{siunitx}
\usepackage{textcomp}
\usepackage[numbers,sort&compress]{natbib}
\usepackage[font=small,labelfont=bf]{caption}
\usepackage[colorlinks=true,allcolors=blue!50!black]{hyperref}
\makeatletter\g@addto@macro\bfseries{\boldmath}\makeatother
\newcommand{\Cs}{\ensuremath{C^{*}}}
\newcommand{\Ls}{\ensuremath{L^{*}}}
\newcommand{\SV}{\ensuremath{S_V}}
\newcommand{\Ag}{\emph{A.~graafi}}

\title{Sparse photonic glasses rival the colour saturation of opals without iridescence}
\author{Ullrich Steiner\\[2pt]
\small Adolphe Merkle Institute, University of Fribourg, Chemin des Verdiers 4, 1700 Fribourg, Switzerland\\
\small \href{mailto:ullrich.steiner@unifr.ch}{ullrich.steiner@unifr.ch}}
\date{}

\begin{document}
\maketitle

\begin{abstract}
Photonic glasses, disordered packings of dielectric spheres, produce angle-independent structural colour, but their colour is weakly saturated. The best measured films reach a CIELAB chroma of only $\Cs \le 24$, whereas the blue scales of the longhorn beetle \Ag{} reach $\Cs \approx 35$ with chitin spheres packed at a volume fraction of only 0.55. Combining colloidal simulations with full-wave optics and a single colorimetric analysis of all spectra, this work determines which packing maximises saturation and how it can be made. For a frozen charged colloidal liquid, saturation peaks in the blue at a volume fraction $\phi \approx 0.3$, far below sphere jamming ($\phi \approx 0.64$), and reaches $\Cs = 63$, compared with $\Cs\approx31$ for a maximally random jammed packing. Arresting the liquid without moving the particles constrains the volume fraction: small
oppositely charged partner particles switched on by a trigger arrest the liquid at $\phi = 0.45$ with an unchanged structure factor and yield $\Cs = 52$. Supercritical drying lowers \Cs{} to 44, still above the beetle. The same structure, enlarged and loaded with a sharp-edged short-wavelength absorber, gives saturated green and red. The explored cadmium chalcogenide nanocrystals are outperformed by the non-toxic carotenoid lutein (green, $\Cs = 68$) and the low-toxicity Pigment Red 254 (red, $\Cs = 52$), with colour purity up to 0.78. In the green and red, these glasses match or exceed the chroma of opals ($\Cs = 59$ and 51), without their iridescence.
\end{abstract}


\section*{Significance}
Photonic glasses, disordered packings of spheres, give structural colours that look the same
from every angle, but they are pale and largely limited to blue. Beetle scales show that far more saturated non-iridescent
blues are possible with packings well below sphere jamming. Simulations identify the packing that maximises saturation, a charged
colloidal liquid at a volume fraction of about 0.3, and show that arresting such a liquid at 0.45 with small oppositely
charged partner particles keeps most of its advantage and exceeds the best beetle scale. With a sharp-edged organic
absorber inside the spheres, the same structure also gives saturated green and red that match or exceed the chroma of
opals, without their iridescence.

\section*{Introduction}
Photonic glasses (PGs) consist of a dense, disordered arrangement of transparent spheres.  Their colour arises from interference: light scattered by the individual spheres (Mie scattering) adds up constructively within a narrow band defined by the short-range correlations of the packing. These correlations typically give rise to a single peak in the structure factor \cite{Magkiriadou2014,Hwang2020}.  Unlike structural colours arising from ordered lattices, PGs are not iridescent. Like other structural colours, they are fade-resistant and can be made from colourless, non-toxic materials \cite{Forster2010,Garcia2010,Goerlitzer2018}.  Nevertheless, PGs are usually pale due to incoherent multiple scattering \cite{Hwang2020}.  While broadband absorbers suppress the multiply scattered light, they also absorb some of the light in the reflectance peak, darkening the colour \cite{Forster2010,Iwata2017,Hwang2021}. Green and especially red PGs have been elusive because the sphere form factor favours backscattering at short wavelengths \cite{Magkiriadou2014,Jacucci2020}. 

Structural colour in nature has been shown to arise from sphere assemblies, particularly in birds \cite{Dufresne2009} and beetles \cite{Djeghdi2024}. These structures are often described as a ``close packing of relatively monodisperse spheres'' \cite{10.1098/rsif.2012.0191}, i.e.\ as natural PGs, yet their colours are much more saturated than those of synthetic ones. Three-dimensional tomography of \Ag{} longhorn beetle scales revealed chitin spheres \cite{Djeghdi2024} packed at a volume fraction of $\phi \approx 0.55$ (\emph{SI}), well below that of maximally random jammed (MRJ) assemblies with $\phi\approx0.64$ \cite{PhysRevLett.84.2064}. 

Building on these observations, the present work hypothesises that colour saturation could be enhanced by reducing the sphere volume fraction below that of MRJ assemblies. However, since assemblies of touching spheres with $\phi<0.64$ are structurally unstable without support, questions arise as to how such packings might be achieved and what their colour response would be.

Supported by molecular dynamics (MD) and Monte Carlo simulations, this article presents a new approach to creating structurally stable, \textit{sparse}, brightly coloured PGs. In the CIELAB colour space, chroma (\Cs{}) is the colourfulness of a colour relative to the brightness of a similarly lit white.  \Cs{} is used as the metric in this manuscript to optimise the colour response of sparse PGs.

First, the volume fraction of a charged colloidal liquid is optimised to maximise \Cs{}, regardless of stability considerations. Next, structurally stable packings below the MRJ limit are explored and optimised for \Cs{} using a `glue' that fixes the spheres in place without rearranging them. 
The spectral response of all simulated assemblies is computed with full-wave finite-difference time-domain (FDTD) simulations, and \Cs{} is extracted from these spectra. Finally, sharp-edged absorbers are added inside the spheres to produce saturated green and red PGs.

\section*{Results}

\subsection*{The benchmark: \Cs{} values of published PGs}
\begin{figure*}
\centering
\includegraphics[width=\linewidth]{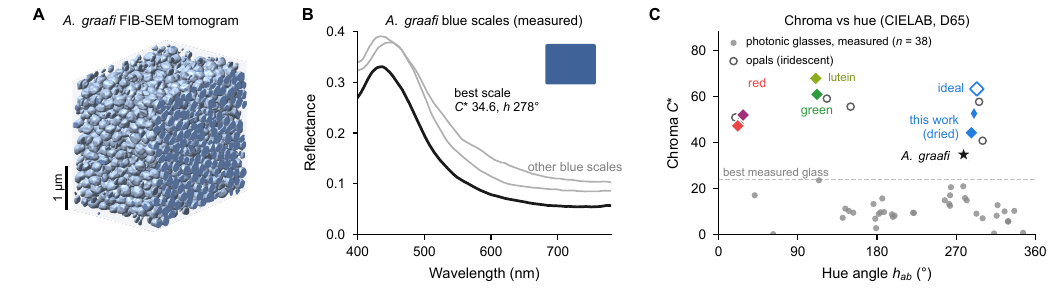}
\caption{The biological benchmark. (\emph{A}) Three-dimensional rendering of the segmented focused-ion-beam scanning electron microscopy (FIB-SEM) tomogram of a blue \Ag{}
scale \cite{Djeghdi2024} ($2.8\times1.9\times3.0$~\textmu m, chitin volume fraction $\phi \approx 0.55$ in the interior). An interactive 3D version is available as \emph{SI}, Dataset~S1. (\emph{B}) Measured reflectance of the best blue scale (black; $\Cs = 34.6$,
$h = 278^\circ$) and of two other blue scales (grey); the swatch shows the rendered colour. (\emph{C}) Chroma against
hue for 38 measured PG spectra on an absolute reflectance scale (grey circles)
\cite{Magkiriadou2014,Hwang2020,Hwang2021,Schertel2019,Lee2018}, opals (open circles, shown for reference)
\cite{Lee2018,Goerlitzer2018}, \Ag{} (star) and the Coulomb-arrested liquid of this work (Figs.~\ref{fig:colour}--\ref{fig:colours}): blue after
supercritical drying (large diamond) and wet (small diamond), green with CdS and with lutein, and red with CdS$_{0.7}$Se$_{0.3}$ and Pigment Red 254.
The open diamond is the frozen charged liquid at the optimum ($\phi = 0.30$, Fig.~\ref{fig:colour}). The dashed line marks the best measured PG.}
\label{fig:benchmark}
\end{figure*}

All spectra, simulated and published, were evaluated in the same way, giving the CIELAB lightness \Ls, chroma \Cs{} and hue angle $h$ (\emph{Methods}).
A total of 107 reflectance spectra from 12 articles on PGs, photonic balls and colloidal crystals were digitised. This procedure reproduces the only published CIELAB value of a PG ($\Cs = 14.8$; published: 14.7 \cite{Hwang2021}). On an absolute reflectance scale, the best PGs have \Cs{} values of 17--24 (Fig.~\ref{fig:benchmark}C) \cite{Magkiriadou2014,Schertel2019,Hwang2021,Lee2018}. Opals (close-packed colloidal crystals) reach 41--59 but are iridescent.

Raw spectra from the original \Ag{} study \cite{Djeghdi2024} show that the published blue spectrum (Fig.~\ref{fig:benchmark}B) is the best of 43 blue scales ($\Cs = 34.6$, $\Ls = 41.3$, $h = 278^\circ$, peak at 435~nm); the median is 24. This scale serves as the benchmark: an isotropic, absorber-assisted (melanin) natural structure with a violet-blue hue.

\subsection*{The optimal packing fraction is far below jamming}
All structures use polystyrene (PS) spheres with a tri-modal size distribution (s.d.\ 5.0\,\%; \emph{Methods}), which suppresses crystallisation. Colloidal liquids with a surface potential of $-20$~mV, a Debye length of
30~nm, and a 44~$k_\mathrm{B}T$ repulsion at contact were first generated by Monte Carlo and frozen in place at volume fractions $\phi = 0.15$--0.60. The reflectance of $\approx$2.7-\textmu m films was computed with Tidy3D \cite{Tidy3D} for light incident from air onto an ideal black backing, the geometry of a beetle scale on its dark cuticle (\emph{Methods}). As the colour peak depends on $\phi$ through the effective index and the
peak wavevector, the size of the spheres was scaled for each structure so that the reflectance peak sits at
$\approx$430~nm (`hue matched'; mean sphere diameter $d = 179$~nm at $\phi = 0.30$, 190~nm at 0.45).

The colour can be related to the structure of the packing. In single scattering, the waves scattered by the spheres
add up according to the volume-weighted structure factor $\SV(k)$ (wavevector $k$), which equals $S(k)$ for monodisperse spheres and
is the quantity that enters single scattering in polydisperse packings. For backscattering it is evaluated at $q = 4\pi n_\mathrm{eff}/\lambda$, with $n_\mathrm{eff}$ the effective index of the film. The first peak of $\SV(k)$
reflects the most frequent distance between neighbouring spheres: its position sets the hue, and its height measures
how well defined this distance is, i.e.\ how selectively the packing reflects one band. $\SV$ at the
backscattering wavevector of red light (700~nm) measures the red backscattering; as red light dilutes a blue colour, a saturated blue requires a low value (Fig.~\ref{fig:structures}B, inset).

\Cs{} has a broad maximum (\emph{SI}, Fig.~S3A). A weighted parabola fitted to the data between $\phi = 0.15$ and 0.40 (means of four realisations from 0.25) gives
an optimum at $\phi = 0.294 \pm 0.004$ with $\Cs = 63.4 \pm 0.5$. At $\phi = 0.30$,
$\Cs=63.2 \pm 1.5$. Below $\phi \approx 0.25$ the short-range order diminishes (the $\SV$ peak drops from 3.8 to 2.1 at
$\phi = 0.15$; \emph{SI}, Fig.~S3B) and \Cs{} declines. As $\phi$ exceeds 0.35, \Cs{} declines as well, to 55.7 at $\phi = 0.45$ and 50.8 at 0.50.
However, the $\SV$ peak continues to rise while $\SV$ at the backscattering wavevector of red light declines
(\emph{SI}, Fig.~S3B, inset). Both trends favour saturation in single scattering, yet \Cs{} falls. At fixed film thickness, a denser film does not scatter more strongly at the peak: as the effective index of the film rises, the index contrast of the spheres with their surroundings falls, and the scattering mean free path at the peak grows (from 2.1 to 2.8~\textmu m between $\phi = 0.30$ and 0.55). At the same time, the off-peak background doubles, about half through reflection at the film surfaces and half through single diffuse scattering (\emph{SI}). The structure factor alone captures neither effect.
The optimal PG is therefore not a dense packing, but a dilute, strongly correlated `liquid'.

\subsection*{Four sphere packings}
\begin{figure}
\centering
\includegraphics[width=\linewidth]{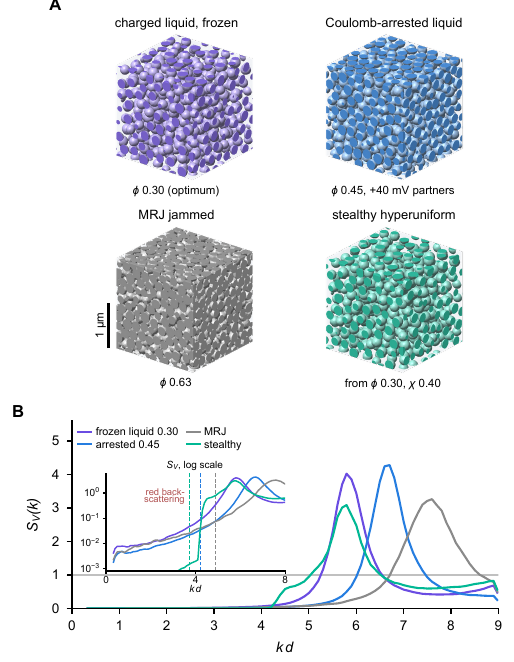}
\caption{The four structures (tri-modal PS spheres, s.d.\ 5.0\,\%). (\emph{A}) Three-dimensional renderings of
$2 \times 2 \times 2$~\textmu m blocks (at a mean diameter of 210~nm) of the frozen charged liquid at the optimum
($\phi = 0.30$), the liquid arrested by partner particles at $\phi = 0.45$ (PS spheres only), the MRJ packing
($\phi = 0.63$) and the stealthy hyperuniform packing derived from the $\phi = 0.30$ liquid ($\chi = 0.40$), drawn as
the \Ag{} tomogram in Fig.~\ref{fig:benchmark}A (sphere surfaces light, cut faces dark).
(\emph{B}) Volume-weighted structure factor $\SV(k)$ (frozen and arrested liquid: mean of four realisations). Inset:
logarithmic scale; dashed, backscattering wavevector of 700~nm light in each hue-matched film.}
\label{fig:structures}
\end{figure}

Four structures are compared in Fig.~\ref{fig:structures}A: the frozen liquid at the optimum, $\phi = 0.30$; the liquid arrested by partner particles at $\phi = 0.45$ (next section); an MRJ packing,
$\phi = 0.633$, made by fast compression and energy minimisation \cite{OHern2003}; and a stealthy hyperuniform packing
obtained from the $\phi = 0.30$ liquid by minimising the volume-weighted spectral density below a cutoff $K$ (constrained fraction $\chi = 0.40$) \cite{Batten2008,Torquato2018}.

Their $\SV(k)$ are compared in Fig.~\ref{fig:structures}B. The charged liquids have the highest peaks: 4.03 for the
frozen liquid at $\phi = 0.30$ and 4.28 (full width at half maximum 0.7) for the arrested liquid at $\phi = 0.45$, well above the
Hansen--Verlet value of $\approx 2.85$ at which a monodisperse liquid freezes \cite{Hansen1969}. They remain amorphous: after 100\,000 Monte Carlo sweeps at $\phi = 0.30$, 0.8\,\% of the spheres are crystal-like (bond-order
criterion; \emph{SI}). The MRJ packing has a lower and broader peak (3.26, width 1.1).
The stealthy packing has no long-wavelength fluctuations, but its peak is lower (3.09), and a shoulder appears on its low-$k$ side, just above the cutoff $K$, as is generic for stealthy packings \cite{Torquato2018}. The peak position follows
the density: $kd = 5.8$, 6.7 and 7.6 at $\phi = 0.30$, 0.45 and 0.63.
The structures also differ in the number of direct contacts. Counting spheres with a surface gap below 20~nm as touching, the wet arrested liquid has 1.0
contacts per sphere (held together by `glue' particles), the supercritically dried
film 2.6, the capillary-dried film 5.2, MRJ 8.7 and the whole \Ag{} tomogram 5.7. Both assemblies at $\phi = 0.30$ have almost no contacts.

\subsection*{Arresting and drying the liquid}
The repulsive liquid exists only in suspension and would be destroyed on drying; the charged liquid must therefore be arrested. Activating a short-range attraction of 10~$k_\mathrm{B}T$ is ineffective (\emph{SI}). Instead, small oppositely charged partner particles are used. PS spheres carry a surface potential of $-20$~mV and a polymer brush (10~nm) and form a repulsive liquid at a Debye length of 30~nm. Neutral partner particles ($d_p = 60$~nm, 1.7 per PS sphere) are inserted into the interstices and then switched to $+40$~mV, e.g.\ through a change in pH. This step was modelled with the open-source MD package PACSim \cite{Hollmer2026,Eastman2017}.

\begin{figure*}
\centering
\includegraphics[width=\linewidth]{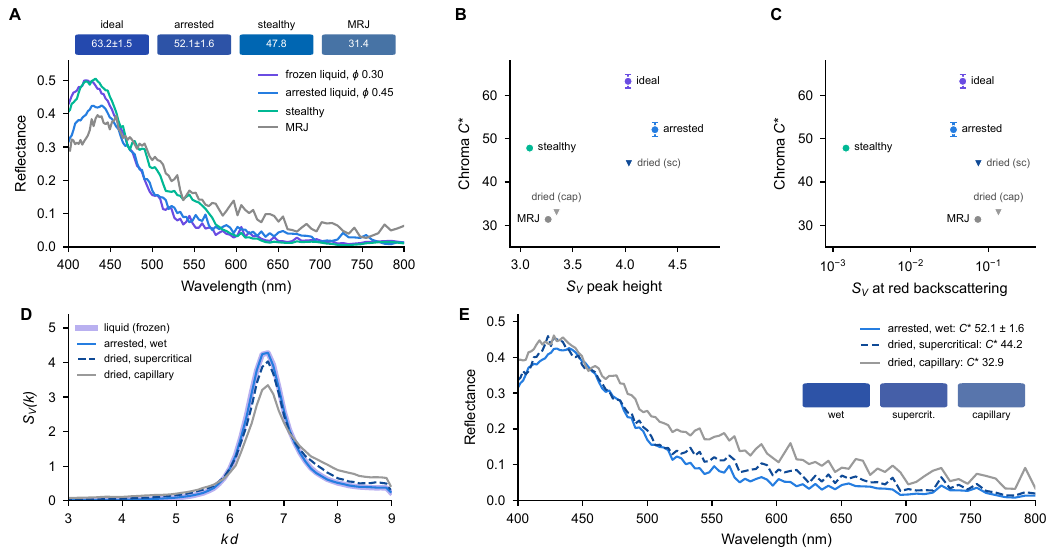}
\caption{Colour of the four hue-matched structures and of the dried use case. (\emph{A}) Reflectance (frozen
and arrested liquid: mean spectrum of four realisations; \Cs{}: mean $\pm$ s.d.); swatches show the
rendered colour. (\emph{B}) \Cs{} vs.\ first $\SV$ peak height. (\emph{C}) \Cs{} vs.\ $\SV$ at the
backscattering wavevector of 700~nm light in each film. Triangles: the $\phi = 0.45$ arrested liquid dried supercritically (sc)
or with capillary forces (cap). (\emph{D}) $\SV(k)$ of the $\phi = 0.45$ film: frozen liquid (light line), arrested (both mean of four realisations), and dried without and with capillary forces (one realisation). (\emph{E}) Reflectance and colour of the arrested film,
wet and dried.}
\label{fig:colour}
\end{figure*}

Whether this works depends on $\phi$ (\emph{SI}, Fig.~S3A, squares). At the optimal value of $\phi = 0.30$, the spheres are widely spaced (median surface gap 48~nm), the partners have to pull them together to bridge the gaps, and the arrested film loses almost a third of its chroma ($\Cs = 44.7$ with the best partners, $d_p = 90$~nm; \emph{SI}). At $\phi = 0.50$, the gaps are small (12~nm), but the partners at $+20$ or $+40$~mV no longer bind all spheres into one network. At $+80$~mV (first protocol; \emph{SI}) the structure is perturbed ($\Cs = 45.6 \pm 1.5$). At $\phi = 0.45$, the arrest is complete and gentle. On average, partner bridges connect each PS sphere to 5.4--5.5 neighbours, and 98.3--98.9\,\% of the PS spheres form a single connected network. Of the others, about 1.2\,\% of all PS spheres are not bridged to any neighbour and about 0.2\,\% form isolated pairs or triplets. $\SV$ remains unchanged (mean peak 4.28 before and after; Fig.~\ref{fig:colour}D). Four independent realisations give $\Cs = 52.1 \pm 1.6$ (Fig.~\ref{fig:colour}A). The Coulomb-arrested liquid at $\phi = 0.45$ is the use case of this work. A second route, UV crosslinking of the brushes, also works at $\phi = 0.45$, but only with 17.5~nm instead of 10~nm brushes (\emph{SI}).

Across all structures, \Cs{} is not determined by any single feature of $\SV(k)$, either its peak height or its value at the red backscattering wavevector (Fig.~\ref{fig:colour}B,C). The
arrested liquid has a higher peak and less red backscattering than the frozen liquid at the optimum, yet 11 units less in \Cs{}: 7.5 from the higher packing fraction (\emph{SI}, Fig.~S3A) and 3.6 from the arrest. The stealthy packing has almost no red backscattering; however, its weak peak shifts reflectance into the green (Fig.~\ref{fig:colour}A). MRJ combines a broad peak with a strong red background and gives $\Cs=31.4$, the lowest of the four. Through glass, the MRJ film yields $\Cs=20.9$, like the best measured PGs, suggesting they are close to jammed (\emph{SI}).

Drying is the most damaging step (Fig.~\ref{fig:colour}D,E). It was modelled using bonds that contract to the
dry-brush gap and a stiff wall at that gap, and, optionally, capillary attraction between neighbouring spheres
(\emph{Methods}). Although the partner network retains the film at almost its wet thickness ($\le 0.2$\,\% shrinkage), the $\SV$ peak (one realisation) falls from 4.34 to 3.34 under capillary forces, $\SV$ at low $k$ increases sixfold, and \Cs{} drops to 32.9. Without capillary forces, as in supercritical drying, the peak falls only to 4.03 and \Cs{} to 44.2. Therefore, the dry use case is the supercritically dried film.

\subsection*{Beyond the beetle's hue}
\begin{figure*}
\centering
\includegraphics[width=\linewidth]{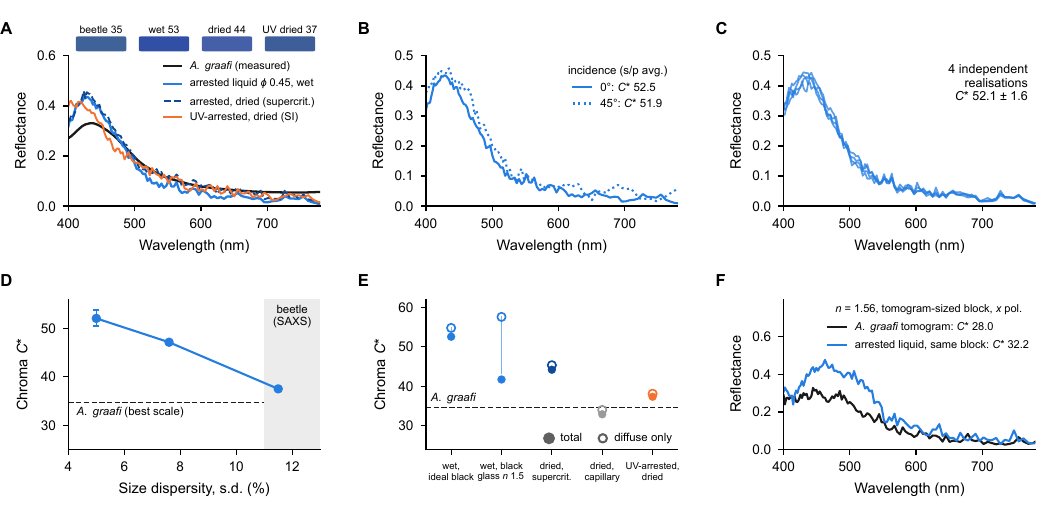}
\caption{Coulomb-arrested liquid ($\phi = 0.45$) at the beetle's hue (mean sphere diameter 190~nm).
(\emph{A}) Arrested liquid wet, after supercritical drying, and UV-arrested and dried (\emph{SI}), vs.\ measured \Ag{} scale. (\emph{B}) Incidence at 0\textdegree{} and 45\textdegree{} (polarisation averaged).
(\emph{C}) Four realisations. (\emph{D}) \Cs{} vs.\ size dispersity: tri-modal (mean
$\pm$ s.d.\ of \emph{C}); Gaussian (7.6 and 11.5\,\%: one realisation each); band (beetle SAXS dispersity).
(\emph{E}) Effect of backing and drying: wet on ideal black backing and on black glass ($n = 1.5$), and after
supercritical drying, capillary drying, and UV arrest followed by drying. (\emph{F}) \Ag{} tomogram vs.\ arrested liquid under identical optics.}
\label{fig:beetle}
\end{figure*}

With a mean sphere diameter of 190~nm, the arrested liquid reflects at the beetle's $\approx$430~nm (Fig.~\ref{fig:beetle}A). Wet,
\Cs{} reaches 52.5 ($\Ls = 36.3$, $h = 290^\circ$; four realisations $52.1 \pm 1.6$, Fig.~\ref{fig:beetle}C),
and $\Cs=44.2$ ($\Ls = 41.6$) after supercritical drying, against $\Cs=34.6$ for the beetle. Its colour purity, as measured
towards the sRGB blue primary \cite{Jacucci2020}, is 0.66 wet and 0.55 dried, against 0.48 for
the beetle and 0.42 for the MRJ film. The colour is non-iridescent; at an incidence angle of 45\textdegree{}, the peak shifts by
1.6\,\% (17\,\% would be expected for Bragg reflection), with \Cs{} remaining at 51.9 (Fig.~\ref{fig:beetle}B). Using black
glass ($n = 1.5$) instead of an ideal black backing causes specular reflection from the low-density layer next to the flat
substrate, lowering \Cs{} to 41.7. Its diffuse colour alone has $\Cs = 57.5$ (Fig.~\ref{fig:beetle}E). The dried
UV-arrested film reaches $\Cs=37.3$.

Size dispersity is the second most important parameter after the packing itself (Fig.~\ref{fig:beetle}D). Gaussian
size distributions of 7.6 and 11.5\,\% s.d.\ lower \Cs{} by $\approx$2.2 units per percent, to 47.1 and 37.5. At 11.5\,\%, within the beetle's dispersity (11--13\,\% by small-angle X-ray scattering, SAXS \cite{Djeghdi2024}), the arrested liquid is within 3 units of the beetle. Finally, the structures were directly compared under identical optical
conditions using a voxelised \Ag{} tomogram and a block of the $\phi = 0.45$ arrested liquid of the same size, both with
$n = 1.56$ (Fig.~\ref{fig:beetle}F). The arrested liquid yielded $\Cs=32.2$ compared to 28.0 for the beetle. Although the beetle's structure is near-optimal for its size distribution, colloids of $\le 5$\,\% dispersity can surpass it.

\subsection*{Green and red PGs}
\begin{figure}
\centering
\includegraphics[width=\linewidth]{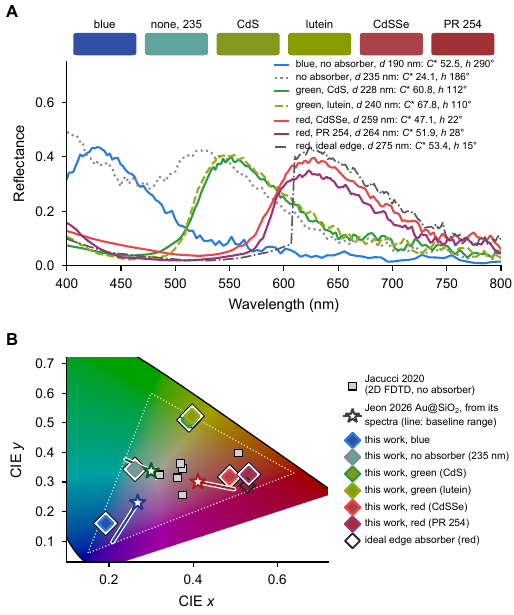}
\caption{Blue, green and red from the Coulomb-arrested liquid ($\phi = 0.45$), with absorbers inside the spheres. (\emph{A}) Reflectance and rendered colour without
absorbers ($d = 190$ and 235~nm) and with CdS (15~vol\,\%, $d = 228$~nm), lutein (2~wt\,\%, 240~nm, dashed),
CdS$_{0.7}$Se$_{0.3}$ (15~vol\,\%, 259~nm) and Pigment Red 254 (264~nm); dash-dot: ideal edge absorber (\emph{SI}). (\emph{B}) CIE 1931 chromaticity of the films
in \emph{A} (diamonds), compared with Jacucci \emph{et al.}\ \cite{Jacucci2020} (squares; 2D FDTD, no absorber) and Jeon \emph{et al.}\ \cite{Jeon2026} (stars, recomputed from their spectra; each line spans the range set by the unknown baseline); open diamond: ideal edge absorber. The dotted line and the + show the sRGB gamut and the D65 white point, respectively.}
\label{fig:colours}
\end{figure}

Enlarging the spheres to shift the peak to longer wavelengths is unsuccessful without assistance (Fig.~\ref{fig:colours}A). Below the
reflectance peak, the diffuse reflectance rises steeply into the ultraviolet as the transport mean free path shrinks
with increasing $d/\lambda$. For a blue film, this rise lies below 400~nm; for larger spheres, it moves into the visible. An arrested liquid comprising 235~nm spheres, which would reflect green light, appears cyan
($\Cs = 24.1$, $h = 186^\circ$), and larger spheres appear purple. This is the well-known absence of green and red
PGs \cite{Magkiriadou2014,Jacucci2020}, and the same applies to the arrested liquid.

An absorber inside the spheres can remove short-wavelength light, as melanin does in many animals, but it must
be selective. A diffusive absorption law fits all simulated absorbing films, $R = R_\mathrm{ll} \exp(-\sqrt{\alpha L_p})$, with $R_\mathrm{ll}$ the reflectance without absorber,
$\alpha = 4\pi k/\lambda$ ($k$: extinction coefficient) and effective path length $L_p \approx 5$--7~\textmu m. Due to the square root, even
weak absorption on the long-wavelength side ($k = 5\times10^{-4}$) results in a 20\,\% peak loss. Therefore, a broadband dye produces magenta rather than red (Disperse Red 1, DR1; \emph{SI}). Saturated colour requires a sharp long-pass edge just below the reflectance peak, with $k \gtrsim 0.01$--0.05 below the edge and $\lesssim 10^{-4}$ above it.

Semiconductor nanocrystals (quantum dots) are the obvious first choice as their band-edge position is set by composition and size, and the edge is intrinsically sharp. CdS nanocrystals (15~vol\,\% in the spheres;
band edge $\approx$515~nm) in the arrested liquid containing 228~nm spheres produce $\Cs = 60.8$ at $h = 112^\circ$ (peak 551~nm,
$\Ls = 59.5$). For red, CdS$_{0.7}$Se$_{0.3}$ (CdSSe; 15~vol\,\%, 259~nm) yields $\Cs = 47.1$ at $h = 22^\circ$ (Fig.~\ref{fig:colours}A). 

However, cadmium compounds are toxic, ruling them out for most colour applications. Non-toxic or low-toxicity dyes and pigments with sufficiently steep absorption edges were therefore examined (absorption spectra in \emph{SI}, Fig.~S5A). Surprisingly, these perform better than the nanocrystals. The carotenoid lutein, a food colourant, gives $\Cs = 67.8$ at
$h = 110^\circ$ (peak 548~nm, $\Ls = 60.7$) at just 2~wt\,\% in 240~nm spheres (Fig.~\ref{fig:colours}A, dashed; \emph{SI}). Its absorption edge
($\approx$505~nm) lies slightly to the blue of the CdS edge. Pigment Red 254 (PR~254; diketopyrrolopyrrole,
$d = 264$~nm), widely used in plastics and paints, gives $\Cs=51.9$ at $h = 28^\circ$; its reflectance spectra
\cite{CHSOS_PR254} show absorption ending within $\approx$10~nm of the edge (\emph{SI}). An ideal
edge absorber gives slightly more, $\Cs=53.4$ at $h = 15^\circ$ ($d = 275$~nm, $x$ polarisation; \emph{SI}). 

The organic absorbers perform best in the blue part of the spectrum. At 15~vol\,\%, the nanocrystals increase the sphere index to 1.68--1.73. In contrast, lutein and PR~254 leave it close to the PS value (1.58--1.66). Consequently, the strongly absorbing spheres reflect less light from their surfaces within the absorption band. Between 425 and 500~nm, the lutein PG reflects 0.026--0.037 vs.\ 0.039--0.058 for CdS. This difference alone accounts for about two thirds of the \Cs{} gain. Red PGs behave similarly (mean $R$ at 400--480~nm 0.063 for PR~254, vs.\ 0.087 for CdSSe).

Thus, the green and red PGs reach or exceed the chroma of opals (Fig.~\ref{fig:benchmark}C). The most saturated opals among the digitised spectra give $\Cs = 59.0$
(green) and 50.8 (red) \cite{Lee2018,Goerlitzer2018}, compared to 67.8 for lutein and 51.9 for PR~254 PGs. Only in the blue do the opals remain ahead (57.6 against 52.5). The sphere sizes are within $\approx$1.5 units of the \Cs{} size optimum for each absorber (\emph{SI}). The structure is essential: the same amount of CdSSe in a flat PS film on a black backing gives only $\Cs = 11$ (\emph{SI}, Fig.~S5B). The PG produces colour on a black or transparent background, with the hue set by the sphere size and limited by the absorption edge.

On the CIE diagram (Fig.~\ref{fig:colours}B), the blue, green and red PGs have colour purities of 0.66, 0.72 (CdS), 0.78 (lutein) and 0.53--0.67 (CdSSe, PR~254), as defined by Jacucci \emph{et al.}\ \cite{Jacucci2020}. Their best absorber-free design (Jacucci \emph{et al.}) reaches 0.63 
but is orange. A recent PG of Au@SiO$_2$ particles \cite{Jeon2026}, plotted at purities of 0.94 (red), 0.75 (green) and 0.74 (blue), gives 0.31--0.59, 0.06--0.32 and 0.35--0.81 when recomputed, depending on the baseline (Table~S11); in the red, the Au absorption ends near 500~nm, leaving a background. The CdSSe and PR~254 edges ($\approx$590~nm) cut it to $R \approx 0.02$--0.05 at 480--560~nm.

\section*{Discussion}
For PS spheres, the saturation of non-iridescent structural colour is limited mainly by their packing. Jammed packing, the natural outcome of drying or sedimenting a colloidal suspension, produces \Cs{} values similar to those of the measured PGs. A charged colloidal liquid exhibits a stronger and narrower correlation peak. The packing with the highest \Cs{}-value is
a frozen assembly at $\phi \approx 0.3$, which has about twice the chroma of the jammed packing. However, evolving the same liquid towards stealthy hyperuniformity is unhelpful, as it merely shifts the spectral weight to just above the cutoff. For disordered packings at this density, this cutoff lies well below the colour peak. Consequently, a red-side shoulder broadens the reflection and reduces \Cs{} (from 65 to 48). The beetle's spheres pack at $\phi \approx 0.55$ rather than jamming, which is attributed to specific adhesion \cite{Djeghdi2024}. Synthetically, long-range repulsion followed by arrest with partner particles achieves a
similar packing and, with more uniform spheres, a higher \Cs{} than the beetle.

The near fields show why correlation matters (\emph{SI}, Fig.~S4). At the reflectance peak, the intensity is concentrated in the air just outside the spheres (dipolar near fields). In the frozen liquid at $\phi = 0.30$, the laterally averaged intensity falls twofold from the top to the bottom quarter of the film (1.6 in the arrested liquid, 1.5 in MRJ): the strong correlation peak returns the light at the reflectance peak within the first micrometre. In the denser packings, more of the field energy is held in laterally propagating, multiply scattered waves trapped by total internal reflection (60\,\% at mid-depth in MRJ, 47\,\% in the frozen liquid); the peak reflectance ($x$ polarisation) falls from 0.52 to 0.41, and in MRJ the brightest hot spots lie between touching spheres.

The optimum at $\phi \approx 0.3$ cannot be arrested directly. Partner particles are required to bridge the gaps between the spheres. At $\phi \approx 0.3$, the gaps are too wide; at $\phi=0.50$, the bridges no longer percolate without strong charges that perturb
the structure. At $\phi = 0.45$, the arrest leaves the structure factor unchanged and retains 82\,\% of the optimum saturation. Drying is pivotal in determining the outcome. Capillary forces between neighbours eliminate most of the advantage, and supercritical drying, or possibly a stiff brush shell, is required. Fixing the structure at $\phi \approx 0.3$ without moving the spheres, for example by turning
the surrounding medium into an aerogel, could approach the optimum.

The proposed route utilises established chemistry \cite{Hueckel2020,Zang2025}. (i) Brush-stabilised, weakly charged PS spheres (surface potential $\approx -20$~mV) are dispersed at $\phi = 0.45$ and a Debye length of $\approx 30$~nm ($\approx 0.1$~mM salt), together with small partner particles. (ii) The suspension equilibrates as a repulsive liquid; a few percent size dispersity prevents crystallisation. (iii) The partners are switched on, e.g.\ by a pH change, and arrest the structure without displacement. (iv) The film is dried supercritically on a black backing and viewed from the free surface. The sphere size is key to determining the colour; for green and red, a sharp-edged absorber inside the spheres removes the short-wavelength background. With such an absorber, the PG matches or exceeds the chroma of opals in the green and red, without their iridescence.

Several limitations remain. The colloidal dynamics use scaled masses, so the arrest kinetics must be checked experimentally. Drying is modelled coarsely, and the absorber models rely on digitised or modelled optical constants (\emph{SI}). The PS films of the main figures are 2.7--3.9~\textmu m thick. Without an absorber, \Cs{} levels off above $\approx$2~\textmu m (\emph{SI}), but thicker films are expected to add multiply scattered background, whereas an absorber removes the long paths; the best thickness should therefore depend on the absorber loading. The role of the sphere index, which raises both peak and background, remains to be explored. Experimental verification is in progress.

\section*{Materials and Methods}
\subsection*{Structures} Periodic boxes of 1900--6700 polydisperse spheres (tri-modal, 0.93/1/1.07 times the mean
diameter in number ratio 1:2:1, unless stated) were generated as follows (details in \emph{SI}). Charged liquids: NVT
Monte Carlo of hard spheres with a screened Coulomb repulsion ($-20$~mV, Debye length 30~nm, water) at $\phi = 0.15$--0.60,
four independent realisations at $\phi = 0.25$--0.40. MRJ: fast compression with energy minimisation \cite{OHern2003}.
Stealthy packing: the best $\phi = 0.30$ liquid with the volume-weighted spectral density minimised below a cutoff $K$ (constrained fraction $\chi = 0.40$) \cite{Batten2008}. Arrest and drying: molecular dynamics in OpenMM and PACSim \cite{Eastman2017,Hollmer2026}. Partner particles ($d_p = 60$~nm, 1.7 per PS sphere) are inserted neutral and switched to
$+40$~mV; drying contracts partner--sphere bonds to a dry-brush gap of 12~nm, with a capillary attraction between neighbours
(20~$k_\mathrm{B}T$; 0 when supercritical) and contraction along $z$ only; partners are optically PS (doped like the spheres in absorbing films).

\subsection*{Structure metrics} $\SV(k) = \chi_V(k)/(\rho\langle v^2\rangle)$ at wavevector $k$, with $\chi_V$ the spectral density of the volume fraction, $\rho$ the number density and $\langle v^2\rangle$ the mean squared sphere volume, shell-averaged over the allowed wavevectors of the box (PS spheres only; Hann-windowed for
non-periodic blocks).

\subsection*{Optics} Reflectance at normal incidence (400--800~nm) was computed with Tidy3D \cite{Tidy3D} (20 grid steps per wavelength; Meep \cite{Oskooi2010} for films viewed through glass and the thickness series) with periodic lateral boundaries (cell 2.9--5.2~\textmu m; tomogram comparison: non-periodic blocks) and PS described by a Sellmeier model \cite{Sultanova2009}. Specular reflection is the zero diffraction order. Unless stated otherwise, films are 2.7--3.9~\textmu m thick (blue to red), light comes from air onto an ideal black backing, and spectra are polarisation averaged. Finer grids agree to 0.2 units of \Cs{}, Meep to 1.8 (\emph{SI}). Hue matching:
each structure was scaled so that its first $\SV$ peak, converted with the Maxwell Garnett effective index, falls at
the same wavelength (mean diameters 152--201~nm, peaks at $\approx$430~nm). Absorbers were described by pole fits to $n, k$, including the Kramers--Kronig index change; sharp edges were computed
as an absorbing and a lossless run joined with the calibrated absorption law (ideal edge: concatenated; \emph{SI}). Optical constants:
CdS$_{1-x}$Se$_x$ from measured CdS data \cite{Treharne2011}, shifted to the alloy band gap and mixed with PS (Maxwell Garnett); PR~254 from published spectra \cite{Jeong2009,CHSOS_PR254}; lutein from its spectrum in olive oil \cite{Bernstein2010}; DR1 as a Gaussian band (\emph{SI}).

\subsection*{Colorimetry} CIE 1931 2\textdegree{} colour-matching functions and illuminant D65 (380--780~nm)
\cite{CIE2004}, CIELAB with the D65 white; spectra were held constant below 400~nm ($\le 0.2$ in \Cs). Colour purity is
the distance of the chromaticity from the D65 white point, normalised to that of the sRGB primary of the same hue
\cite{Jacucci2020}. Literature spectra were digitised from published figures (\emph{SI}).

\subsection*{Use of AI} The AI system Claude (Anthropic; Claude Opus 5.5 through Claude Code) wrote the simulation
and analysis code, ran and analysed the simulations, digitised the literature spectra, and drafted the manuscript, SI and figures. All work was done under the detailed direction of the author, who set the research questions, supplied data, made the decisions, and reviewed all results and text (details in \emph{SI}). The author takes full responsibility for the content.\par

\section*{Data, Materials, and Software Availability}
All code
and the data needed to reproduce the figures are available on
Zenodo (DOI \url{10.5281/zenodo.25585127}). The structures, FDTD run definitions and near-field data are deposited on Zenodo (DOI \url{10.5281/zenodo.25585184}). PACSim is available at \url{https://github.com/hocky-research-group/PACSim}.

\section*{Acknowledgments}
The author thanks K.~Djeghdi and C.~Schumacher for the raw \Ag{} spectra and tomogram. Useful discussions with F.~Hemmann and M.~Saba are acknowledged. This study was financially supported by the ERC Advanced Grant PrISMoID (Grant No.\ 833895), the Adolphe Merkle Foundation, and the National Center of Competence in Research (NCCR) for Bio-Inspired Materials (Grant No.\ 205603).

\section*{Author contributions}
U.S. designed the research, directed the AI-assisted simulations and analysis, and wrote the paper.

\section*{Competing interests}
The author declares no competing interests.

\bibliographystyle{unsrtnat}
\bibliography{refs}

\end{document}


\maketitle
\tableofcontents

\section{Overview of the simulations}\label{sec:overview}
\paragraph{Workflow.} All structures were generated and analysed in the same sequence of steps. A periodic box of
spheres is first generated by Monte Carlo simulation or energy minimisation. The charged liquid is then arrested, either
by partner particles (PACSim molecular dynamics) or by UV crosslinking of the brushes (OpenMM), and in some cases dried
(OpenMM). A film slab (2.7--3.9~\textmu m thick) is cut from the box and rescaled to the target mean diameter, its
reflectance is computed by FDTD (Tidy3D, with Meep for cross-checks and films on glass), and the colour is calculated
from the spectrum. Table~\ref{tab:code} lists the scripts and settings of each step. Structures are stored as GSD files
at every stage and spectra as CSV or NPZ files, each with the run arguments in a JSON file, so that every number in the
paper can be traced to one structure file and one run record. All random seeds are fixed and recorded.

\begin{table}[!htb]
\centering\small\renewcommand{\arraystretch}{1.3}
\caption{Simulation steps, scripts and settings. Times on an Apple-silicon laptop unless stated.}
\label{tab:code}
\begin{tabular}{@{}>{\raggedright\arraybackslash}p{0.12\linewidth}>{\raggedright\arraybackslash}p{0.23\linewidth}>{\raggedright\arraybackslash}p{0.42\linewidth}>{\raggedright\arraybackslash}p{0.14\linewidth}@{}}
\toprule
step & script & method and key settings & cost\\
\midrule
charged liquid & \texttt{make\_yukawa.py} & NVT Monte Carlo of hard spheres with linear-superposition Yukawa repulsion
($-20$~mV, Debye length 30~nm, water); fixed maximum displacement 8~nm (acceptance $\approx$0.4), cutoff
$2r_\mathrm{max} + 6\kappa^{-1}$ ($r_\mathrm{max}$: largest radius; $\kappa^{-1}$: Debye length), Numba-compiled; 10\,000 sweeps & $\approx$10~min\\
MRJ & \texttt{make\_mrj.py} & fast compression by radius scaling, minimisation of harmonic overlaps with the fast inertial relaxation engine (FIRE) \cite{Bitzek2006}, bisection to
the jamming point & minutes\\
stealthy & \texttt{make\_stealthy.py} & minimisation of the volume-weighted spectral density below $K$ plus an overlap
penalty (L-BFGS-B, SciPy), $\chi = 0.40$; final FIRE step removes residual overlaps & $\approx$1~h\\
partner arrest & \texttt{charged\_lock/}, PACSim & partners inserted neutral, FIRE gap relaxation; stage A 60\,000
steps neutral, stage B 150\,000 steps at $+40$~mV (settings in Section~\ref{sec:structgen}) & a few hours (OpenCL)\\
UV arrest & \texttt{uv\_lock/uvlock.py} & OpenMM, PACSim-form brush and electrostatic potentials plus crosslink bonds
& $\approx$1~h per variant\\
drying & \texttt{dry\_partner.py} & OpenMM; partner--sphere contacts become bonds contracting to the 12~nm dry gap, hard
walls, optional capillary pair attraction, contraction along $z$ & $\approx$1~h\\
metrics & \texttt{structure\_summary.py} \texttt{hyperuniformity.py} \texttt{crystallinity.py} & $\SV(k)$ on the
allowed wavevectors (Hann window for non-periodic blocks); ten Wolde bond order & minutes\\
FDTD & \texttt{tidy3d\_film\_RT.py}, \texttt{meep\_film\_RT.py} & periodic supercell, PML in $z$, flux monitors; Tidy3D: diffraction monitors, $\ge$20 grid steps per wavelength in the medium; Meep: zero-order DFT fields, uniform 25~nm grid (Section~\ref{sec:optics}) & Tidy3D (cloud); Meep $\approx$1~h per polarisation (10 cores)\\
absorbers & \texttt{cdsse.py}, \texttt{pr254.py}, \texttt{lutein.py}, \texttt{join\_split\_runs.py} & $n, k$ models with
the Kramers--Kronig index change, pole fits, split runs joined with the diffusive absorption law & seconds\\
colour & \texttt{film\_colour.py} & tabulated CIE 1931 2\textdegree{} observer and D65, 1~nm steps & seconds\\
\bottomrule
\end{tabular}
\end{table}

\paragraph{Software.} The simulations used Python 3.12 with NumPy 2.5, SciPy 1.18, Numba, Matplotlib 3.11 and gsd 5.0,
OpenMM 8.6 \cite{Eastman2017}, PACSim \cite{Hollmer2026} (commit 8243ab0, unmodified), Tidy3D 2.13 \cite{Tidy3D} and
Meep 1.36 \cite{Oskooi2010}. They were run under macOS on Apple silicon, with OpenMM on the CPU and OpenCL platforms.

\paragraph{Units.} PACSim works in nm, ps, kJ/mol and amu. As in the PACSim examples, the masses are scaled, so MD
times are not physical times. The code is available as described in Section~\ref{sec:code}.

\section{Structure generation}\label{sec:structgen}
All structures are periodic, polydisperse packings of PS spheres. Unless stated otherwise, the diameters are tri-modal
(195, 210 and 225~nm in a number ratio of 1:2:1; s.d.\ 5.0\,\%), and the boxes contain 1900--6700 spheres (4772 for
the arrested liquid at $\phi = 0.45$). Script names refer to the code repository (Section~\ref{sec:code}).

\paragraph{Maximally random jammed packing (\texttt{make\_mrj.py}).} Random positions at low $\phi$ are compressed
by scaling the radii. After each step, the harmonic overlap energy $U = \sum (1 - r_{ij}/\sigma_{ij})^2$ ($r_{ij}$: centre distance, $\sigma_{ij}$: contact distance) is minimised
with FIRE \cite{Bitzek2006}. $\phi$ is increased until the minimum energy remains finite, and the jamming point is then
located by bisection between the last unjammed and the first jammed state \cite{OHern2003}. The resulting packing has
$\phi = 0.633$, 6.4 touching neighbours per sphere (8.7 with a surface gap below 20~nm, the criterion of the main text) and 0.2\,\% crystal-like particles (Section~\ref{sec:metrics}).

\paragraph{Stealthy hyperuniform packing (\texttt{make\_stealthy.py}).} Collective-coordinate optimisation
\cite{Batten2008} minimises
\begin{equation}
\Phi = \frac{\sum_{0<|k|<K}|\rho_V(\mathbf{k})|^2}{\sum_j m_j(k)^2} + w\!\!\sum_{\text{overlaps}}\!\!(1-r_{ij}/\sigma_{ij})^2,
\qquad \rho_V(\mathbf{k}) = \sum_j m_j(k)\,e^{i\mathbf{k}\cdot\mathbf{r}_j},
\end{equation}
where $m_j(k)$ is the sphere form factor and $w$ the weight of the overlap penalty. At $\Phi = 0$, the spectral density of the volume fraction vanishes below
$K$, which is the two-phase form of stealthiness relevant to optics. $M$ wavevectors are constrained, giving
$\chi = M/3N_s = 0.40$ ($N_s$: number of spheres). The optimisation starts from the $\phi = 0.30$ frozen liquid (realisation s4; the four independent realisations of each liquid are labelled s1--s4), so the stealthy packing also has $\phi = 0.30$. It gives $\Cs = 47.8$, against 65.5 for realisation s4 itself.

\paragraph{Charged liquid (\texttt{make\_yukawa.py}).} The charged liquid consists of hard spheres with a
linear-superposition Yukawa repulsion, $U_{ij}/k_\mathrm{B}T = \ell_\psi a_i a_j r^{-1} \exp[-\kappa(r-a_i-a_j)]$, where $a_i$ are the radii, $r$ is the centre distance and
$\ell_\psi = 4\pi\varepsilon\varepsilon_0 \psi^2/k_\mathrm{B}T$, in water with $\psi = -20$~mV (44~$k_\mathrm{B}T$ at contact) and
$\kappa^{-1} = 30$~nm. It was equilibrated by NVT Monte Carlo for 10\,000 sweeps at $\phi = 0.15$--0.60
(Section~\ref{sec:phi}), with four realisations at the key values. The frozen liquids are the final configurations.
An arrest by short-range attraction, in which the repulsion is switched off and a square well of 10~$k_\mathrm{B}T$ depth and 10~nm range is
switched on, was tested at $\phi = 0.50$ with diffusive Monte Carlo moves of 3~nm. It rearranges the packing within
50--2000 sweeps and raises the hyperuniformity index $H = \SV(k\to0)/\SV(k_\mathrm{peak})$ from 0.008 to 0.022--0.056. A slow, aggregating arrest therefore
does not preserve the structure of the liquid.

\paragraph{Coulomb arrest by partner particles (\texttt{charged\_lock/}, \texttt{lock.sh}).} The surface gaps of the
charged liquid are first relaxed to $\ge 3$~nm with FIRE. Partner particles ($d_p = 60$~nm) are then inserted into the
interstices at surface gaps of at least 15~nm from all PS spheres. Of the three partners per PS sphere attempted,
1.70--1.73 fit at $\phi = 0.45$, i.e.\ $\approx$8200 partners for 4772 PS spheres. The partner masses follow the Stokes
scaling of the diffusion coefficient. The PACSim \cite{Hollmer2026} simulations use a Langevin integrator at
$T = 298$~K with a friction of 1~ps$^{-1}$ and a time step of 0.03~ps (scaled units), a dielectric constant of 80, a
Debye length of 30~nm, brushes of 10~nm length and 0.09~nm$^{-2}$ grafting density, a cutoff factor of 6 and periodic
boundaries. The PS spheres carry $-20$~mV. In stage A (60\,000 steps) the partners are neutral; in stage B
(150\,000 steps) they are switched to $+40$~mV, the use case ($+20$ and $+80$~mV are compared in
Section~\ref{sec:locks}). The protocol was first tested at $\phi = 0.50$, with one partner ($d_p = 50$~nm) per PS sphere
at $+80$~mV. This `first protocol' film is used only for the convergence check, the absorption law, the thickness series and the $\phi = 0.50$, $+80$~mV point.

\paragraph{UV arrest of the brushes (\texttt{uv\_lock/uvlock.py}).} Brush and electrostatic potentials of the PACSim
form are implemented in OpenMM. After equilibration in solvent (600\,000 steps, $\Delta t = 0.01$ in scaled units), every pair of
spheres with overlapping brushes (surface gap below twice the brush length) is crosslinked by a harmonic spring on the surface gap. Electrostatics are
then switched off (salt), and the film is dried with a hard wall at the dry-brush gap, contraction of the crosslinks to
that gap, a capillary attraction of 20~$k_\mathrm{B}T$ and a barostat acting along $z$ only ($\approx$1~Pa).
Section~\ref{sec:uv} gives the results at $\phi = 0.45$.

\paragraph{Size tuning, realisations and dispersity.} Films of other mean diameters were obtained by rescaling all
lengths of a structure. The four independent realisations of the arrested liquid (s1--s4) repeat the entire protocol with
new seeds: Yukawa Monte Carlo, partner insertion, PACSim stages A and B, and slab cutting. The films with Gaussian size
distributions (s.d.\ 7.6 and 11.5\,\%, truncated at 2.5 s.d.) were made in the same way.

\paragraph{Interactive 3D views (Dataset S1).} The file \texttt{SI\_3D\_packings.html} displays the packings of main-text Figs.~1A and 2A in any current web browser, without installation or network access. It contains the segmented \Ag{}
FIB-SEM mask of Fig.~1A (2.75\,$\times$\,1.86\,$\times$\,2.96~\textmu m, surface mesh at 30~nm); the
2\,$\times$\,2\,$\times$\,2~\textmu m blocks of the four structures of Fig.~2A, with the PS spheres drawn exactly and cut
at the block faces; and a 0.9\,$\times$\,0.9\,$\times$\,0.9~\textmu m block of the Coulomb-arrested liquid with its
partner particles, which is not shown in the main text and in which the PS spheres can be hidden. The blocks can be
rotated, panned and zoomed, with a scale bar that follows the zoom, and a slider shrinks the PS spheres about their
centres (to 10--100\,\% of the radius) to reveal the inside of the assemblies. The file is generated by
\texttt{make\_si\_3d.py}.

\section{Structure metrics}\label{sec:metrics}
\paragraph{Volume-weighted structure factor.} $\SV(k) = \chi_V(k)/(\rho\langle v^2\rangle)$, where $\chi_V$ is the
spectral density of the volume-fraction field. It is evaluated on the allowed wavevectors of the periodic box and
averaged in shells, using the script \texttt{structure\_\-summary.py}. For monodisperse spheres, $\SV = S$. Along non-periodic axes, a
Hann-tapered sub-window is used, and the transform of the window itself is subtracted analytically
(\texttt{hyper\-uniformity.py}). Table~\ref{tab:sv} summarises the metrics of all structures.

\begin{table}[!htb]
\centering\small
\caption{Structure metrics (simulation boxes; $kd$ is scale-free). $q_\mathrm{red}$: backscattering wavevector of
700~nm light in each hue-matched film, $q = 4\pi n_\mathrm{eff}/\lambda$ (dashed lines in the inset of main-text Fig.~2B).
(4): mean of four realisations.}
\label{tab:sv}
\begin{tabular}{lcccccc}
\toprule
structure & $\phi$ & $\SV$ peak & $kd$ at peak & FWHM ($kd$) & $\SV(kd<1.5)$ & $\SV(q_\mathrm{red})$\\
\midrule
frozen charged liquid (4) & 0.30 & 4.03 & 5.8 & 0.69 & 0.007 & 0.046\\
Coulomb-arrested liquid (4) & 0.45 & 4.28 & 6.7 & 0.70 & 0.004 & 0.035\\
MRJ & 0.633 & 3.26 & 7.6 & 1.10 & 0.005 & 0.073\\
stealthy, $\chi = 0.40$ & 0.30 & 3.09 & 5.8 & 0.70 & 0.000 & 0.001\\
arrested, supercritically dried & 0.45 & 4.03 & 6.7 & 0.70 & 0.011 & 0.074\\
arrested, capillary dried & 0.45 & 3.34 & 6.7 & 0.80 & 0.027 & 0.134\\
UV-arrested, dried & 0.49 & 3.32 & 6.9 & 1.00 & 0.018 & 0.070\\
\bottomrule
\end{tabular}
\end{table}

\paragraph{Crystallinity (\texttt{crystallinity.py}).} Crystal-like particles are counted with the bond-order
criterion of ten Wolde \emph{et al.}\ \cite{tenWolde1996}. For each sphere $i$ and its 12 nearest neighbours $j$
(periodic boxes, PS spheres only) the Steinhardt vector is formed as $q_{6m}(i) = \langle Y_{6m}(\hat{\mathbf r}_{ij})\rangle_j$,
$m = -6,\dots,6$, which describes the orientation pattern of the bonds around $i$. Two neighbours are joined by a
\emph{solid-like bond} if their bond patterns match, i.e.\ if the normalised scalar product
$\sum_m q_{6m}(i)\,q_{6m}^*(j)\,/\,(|\mathbf q_6(i)|\,|\mathbf q_6(j)|)$ exceeds 0.7. A sphere with at least 7 solid-like
bonds is crystal-like; fcc, hcp and bcc environments all qualify, whereas in a liquid or glass the neighbouring bond
patterns are uncorrelated and almost no sphere does. As a positive control, the CsCl crystal of the PACSim cookbook
($6^3$ unit cells, after a short MD run) gives 89\,\% crystal-like particles. In the four structures (one realisation
each), 0.21\,\% (MRJ), 0.03\,\% (stealthy), 0.28\,\% (frozen liquid, $\phi = 0.30$) and 0.90\,\% (arrested liquid,
$\phi = 0.45$) of the spheres are crystal-like, and the Lechner--Dellago averaged $\bar q_6$ \cite{Lechner2008} is 0.17,
0.16, 0.19 and 0.20.

\paragraph{The beetle structure.} The same windowed estimator was applied to the \Ag{} FIB-SEM tomogram
\cite{Djeghdi2024} and to blocks of the same size ($12\times8\times13\,d$) cut from the simulated structures
(Table~\ref{tab:beetlesv}). The first peak of the beetle (2.34) is lower and broader than those of all simulated
structures, including MRJ (2.80).
In the interior of the tomogram, the fitted spheres fill a volume fraction of 0.55 (0.546 for their union, which removes
their small overlaps), and the segmented voxels give 0.575 at least one sphere diameter from the faces. The published
value of 0.49 \cite{Djeghdi2024} refers to the whole segmented volume, whose outer layer, about one sphere diameter
thick along two of the three axes, is only about half filled ($\phi \approx 0.30$). Whether this layer reflects the
segmentation at the faces of the volume or a real feature of the scale cannot be decided from the available data.
The main text uses the interior value, $\phi \approx 0.55$, because it describes the bulk packing.

\begin{table}[!htb]
\centering\small
\caption{Windowed $\SV$ of the \Ag{} tomogram (fitted sphere centres) and of blocks of the same size from the simulated
structures. Peak heights are lower than the periodic values of Table~\ref{tab:sv}, but all rows use the same
estimator.}
\label{tab:beetlesv}
\begin{tabular}{lccccc}
\toprule
structure & $\phi$ & size s.d. & $\SV$ peak & $kd$ at peak & FWHM\\
\midrule
\Ag{} tomogram & 0.55 & 5.8\,\% (watershed; SAXS 12\,\%) & 2.34 & 7.5 & 1.3\\
MRJ & 0.63 & 5.0\,\% & 2.80 & 7.6 & 1.2\\
Coulomb-arrested liquid s1 & 0.45 & 5.0\,\% & 3.50 & 6.7 & 1.0\\
Coulomb-arrested liquid, Gaussian & 0.45 & 11.5\,\% & 2.84 & 6.5 & 1.0\\
frozen charged liquid & 0.30 & 5.0\,\% & 3.26 & 5.8 & 0.9\\
\bottomrule
\end{tabular}
\end{table}

\section{Optics}\label{sec:optics}
\begin{figure}[tbp]
\centering
\includegraphics[width=\linewidth]{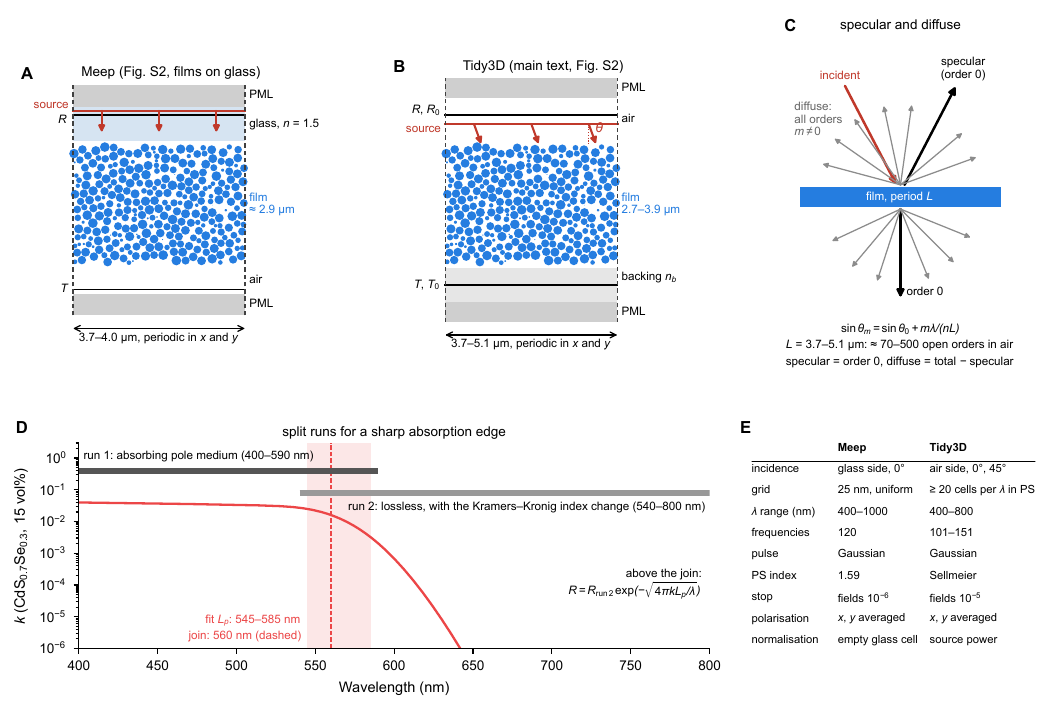}
\caption{FDTD set-ups. (\emph{A}) Meep cell, to scale ($xz$ section through the MRJ film, 210~nm PS spheres): light from
a source in the glass half-space ($n = 1.5$) hits the film; reflection ($R$) and transmission ($T$) planes; PML at
both ends; periodic side faces (dashed). (\emph{B}) Tidy3D cell: light from air at normal or oblique incidence
($\theta$) onto a free film on a backing half-space of index $n_b$ ($n_b = 1$: ideal black); flux and zero-order
monitors give total ($R$, $T$) and specular ($R_0$, $T_0$) values. (\emph{C}) The periodic supercell scatters into
discrete diffraction orders; order 0 is specular, the rest is diffuse. (\emph{D}) Split runs for a sharp absorption
edge, shown for CdS$_{0.7}$Se$_{0.3}$ (15~vol\,\% in PS): an absorbing run with a pole-fitted medium (400--590~nm)
and a lossless run that keeps the Kramers--Kronig index change (540--800~nm); $L_p$ is fitted over 545--585~nm and
the runs are joined at 560~nm. (\emph{E}) Main parameters (full list in Table~\ref{tab:fdtd}).}
\label{fig:setup}
\end{figure}

Both solvers model a laterally periodic supercell of the film: the simulation box is cut from the periodic
structure (lateral period $L$ = 2.9--5.2~\textmu m, Table~\ref{tab:fdtd}), and spheres that cross a lateral face are
added again as periodic images on the opposite side, so the film has no seams. The film normal is $z$; the cells are
closed by perfectly matched layers (PML) in $z$. Fig.~\ref{fig:setup} shows both cells to scale, with an $xz$ section through
the MRJ film.

\begin{figure}[tbp]
\centering
\includegraphics[width=0.55\linewidth]{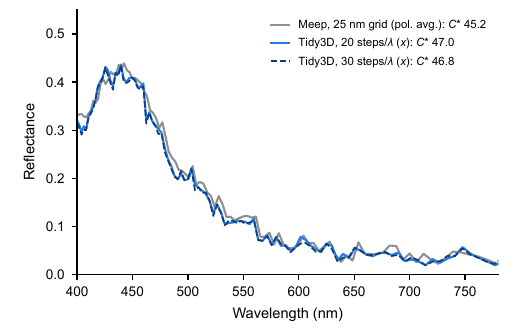}
\caption{Numerical convergence for the 194~nm arrested liquid of the first protocol ($\phi = 0.50$; light from air,
ideal black backing): Meep (25~nm grid, polarisation averaged) against Tidy3D at 20 and 30 steps per wavelength
($x$ polarisation).}
\label{fig:thick}
\end{figure}

\paragraph{Meep (\texttt{meep\_film\_RT.py}; Fig.~\ref{fig:setup}A).} Meep was used for films viewed through glass, for the thickness series (1.0--3.7~\textmu m) and as a cross-check (Fig.~\ref{fig:thick}). The glass half-space ($n = 1.5$) starts at the top of the highest
sphere and continues through the upper PML. The film is surrounded by air ($n_\mathrm{bg} = 1$), and light leaves the
cell through the lower PML, so nothing is reflected from behind the film. From the top, the cell contains the PML
(0.5~\textmu m); in the glass, a planar current source (Gaussian pulse, 400--1000~nm, $E_x$ or $E_y$) 0.7~\textmu m
above the film and the reflection plane 0.1~\textmu m below the source; the film; in air, the transmission plane
0.5~\textmu m below the film; and the lower PML (0.5~\textmu m). The grid is uniform, with 40 cells per \textmu m
(25~nm, i.e.\ 10 cells per wavelength in PS at 400~nm), and Meep's subpixel averaging of $\varepsilon$ is applied at the
sphere surfaces. PS is taken as non-dispersive ($n = 1.59$). After the pulse, the run continues until the field at the
transmission plane has decayed to $10^{-6}$ of its peak. Two reference runs provide the normalisation: an empty
all-glass cell gives the incident flux and the incident field at the reflection plane, which is subtracted from the
film run to obtain the reflected flux, and a small flat glass/air cell calibrates the specular transmission. The fluxes
through the two planes give the total $R$ and $T$ at 120 frequencies. The specular parts follow from the laterally averaged discrete-Fourier-transform (DFT) fields, which select the zero diffraction order: $R_0 = |\langle E - E_\mathrm{inc}\rangle|^2/|\langle
E_\mathrm{inc}\rangle|^2$ and $T_0 = n_\mathrm{bg} |\langle E_t\rangle|^2 / (n_\mathrm{sub}|\langle E_\mathrm{inc}\rangle|^2)$, with $n_\mathrm{sub}$ the index of the incidence medium. The diffuse part is the total minus the specular part (Fig.~\ref{fig:setup}C). $x$ and $y$
polarisation are run separately and averaged. A 3~\textmu m film takes $\approx$50~min per polarisation on 10 CPU
cores. For the cross-check with Tidy3D (Fig.~\ref{fig:thick}), the same cell is run with $n_\mathrm{sub} = 1$, so that
light comes from air and the lower PML acts as an ideal black backing.

\paragraph{Tidy3D (\texttt{tidy3d\_film\_RT.py}; Fig.~\ref{fig:setup}B).} Tidy3D was used for all films of the main text except those viewed through glass and the thickness series, and for the convergence check (Fig.~\ref{fig:thick}). Light comes from air, and a half-space of index $n_b$ fills everything below the
lowest sphere and continues through the lower PML. $n_b = 1$ corresponds to an ideal black (non-reflecting) backing and
$n_b = 1.5$ to black glass. With $\lambda_\mathrm{max}$ the longest wavelength of the run, the cell contains, from the
top, the PML (12 layers); the reflection monitors, $\lambda_\mathrm{max}/4$ above the source; a plane-wave source
(Gaussian pulse covering the band, propagating in $-z$) $\lambda_\mathrm{max}/2$ above the film; the film; the
transmission monitors, $\lambda_\mathrm{max}/2$ below the film inside the backing; and the lower PML, which begins
$\lambda_\mathrm{max}/2$ below the transmission monitors. The lateral boundaries are periodic. At oblique incidence
(45\textdegree{} in main-text Fig.~4B), Tidy3D's fixed-angle plane wave keeps $\theta$ constant at all frequencies, and s
and p polarisation are averaged. The non-uniform automatic grid has at least 20 cells per wavelength at 400~nm in the
local medium ($\approx$12.5~nm in PS), with polarised subpixel averaging of $\varepsilon$ at dielectric interfaces. PS
follows the Sellmeier dispersion of ref.~\cite{Sultanova2009}, and absorbing sphere materials are fitted with Lorentz
poles (Section~\ref{sec:red}). The beetle tomogram enters as a voxel mask (15~nm voxels, $n = 1.56$); its lateral faces, like those of the arrested-liquid block it is compared with, are not periodic. The run time is capped at $500/\Delta f$ ($\approx$1.3--4.3~ps,
where $\Delta f$ is the bandwidth), but the run stops earlier when the field energy in the cell has decayed to
$10^{-5}$. A flux monitor in each plane gives the total $R$ and $T$, normalised to the source power, and a diffraction
monitor in the same plane gives the zero order, $R_0$ and $T_0$. For lossless films, the absorption $A = 1 - R - T$
vanishes up to the energy error ($R + T = 0.994$--0.999). As a validation, a bare glass interface gives $R = 0.040$,
and at 45\textdegree{} it matches the Fresnel result to 1\,\%. A typical cell has $3 \times 10^{7}$ grid cells and
needs up to $7\times10^{4}$ time steps.

\paragraph{Specular and diffuse reflection.} The supercell is a diffraction grating of period $L$: light leaves it
only in the orders $\sin\theta_m = \sin\theta_0 + m\lambda/(nL)$. With $L$ = 2.9--5.2~\textmu m, about 40--530 orders
propagate in air between 400 and 800~nm, which samples the scattered light finely in angle (Fig.~\ref{fig:setup}C). The
zero order is the specular (coherent) part; all other orders together are the diffuse part. The colours in the main
text are computed from the total reflectance, which includes both.

\begin{table}[!htb]
\centering\small
\caption{FDTD parameters.}\label{tab:fdtd}
\begin{tabular}{lll}
\toprule
 & Meep & Tidy3D \\
\midrule
geometry & film on glass, light from the glass$^{a}$ & free film on backing $n_b$, light from air \\
incidence & 0\textdegree & 0\textdegree, 45\textdegree \\
lateral period $L$ & 3.67--3.97~\textmu m & 2.88--5.21~\textmu m \\
film thickness & 1.0--3.7~\textmu m & 2.7--3.9~\textmu m \\
grid & uniform, 25~nm & non-uniform, $\ge$20 cells per wavelength (30 for the check) \\
wavelengths & 400--1000~nm, 120 & 400--800~nm, 101--151 \\
PS index & 1.59 & Sellmeier \cite{Sultanova2009} \\
boundaries & periodic in $x$, $y$; PML in $z$ & periodic in $x$, $y$; PML in $z$ (12 layers) \\
stop criterion & field decay to $10^{-6}$ & field energy decay to $10^{-5}$ \\
normalisation & empty glass cell & source power \\
polarisation & $x$, $y$ averaged & $x$, $y$ (s, p) averaged \\
\bottomrule
\end{tabular}

\smallskip{\footnotesize $^{a}$ Light from air onto an ideal black backing for the comparison in Fig.~\ref{fig:thick}.}
\end{table}

\paragraph{Convergence.} For the 194~nm film of the first protocol ($\phi = 0.50$; light from air, ideal black
backing), Meep with a 25~nm grid gives $\Cs = 45.2$ (polarisation averaged), and Tidy3D gives 47.0 at 20 steps per
wavelength ($\approx$12.5~nm) and 46.8 at 30 steps ($\approx$8~nm; $x$ polarisation). The Meep--Tidy3D difference of 1.8 therefore includes the difference between the polarisation average and $x$ polarisation. The mean $|\Delta R|$ over
400--780~nm is 0.010 between Meep and Tidy3D and 0.003 between the two Tidy3D grids (Fig.~\ref{fig:thick}). The spread
between realisations ($\pm 1.6$ at $\phi = 0.45$) is larger than the discretisation error.

\section{Colorimetry and literature data}
\paragraph{Colour calculation (\texttt{film\_colour.py}).} $X$, $Y$ and $Z$ are computed from the tabulated CIE 1931
2\textdegree{} colour-matching functions and illuminant D65 (380--780~nm in 1~nm steps, identical to those of the
\texttt{colour-science} package) and normalised so that the perfect diffuser has $Y = 100$. CIELAB coordinates are
relative to the D65 white. Spectra that start at 400~nm are held at $R(400)$ down to 380~nm; this changes \Cs{} by at
most 0.2, as checked against the 300--800~nm run. For data in arbitrary units, a `shape-only' chroma is computed after
scaling the spectrum to a maximum of $R = 0.5$ in 400--720~nm. The colour purity is the distance of the chromaticity
from the D65 white point, normalised to that of the sRGB primary of the same hue (blue, green or red) \cite{Jacucci2020}.

\paragraph{Literature spectra.} In total, 107 measured spectra from 12 articles were digitised from vector paths in the
published PDFs where possible, otherwise from raster images. This procedure reproduces the only published CIELAB value of a PG (Hwang \emph{et al.}\ \cite{Hwang2021}: $\Ls = 42.8$, $\Cs = 14.7$; recomputed $\Ls = 42.9$, $\Cs = 14.8$).
Table~\ref{tab:lit} lists the best spectrum of the main sources.

\paragraph{Opal references.} The opal values come from two sources. Lee \emph{et al.}\ \cite{Lee2018} deposited
polycrystalline, close-packed films of silica spheres (195, 228 and 290~nm) from drying drops. These films are
iridescent, and their reflectance was measured with a fibre probe normal to the film, i.e.\ along the [111] direction
of the close-packed layers ($\Cs = 40.7$, 55.5 and 47.6 for blue, green and red). Goerlitzer \emph{et al.}\
\cite{Goerlitzer2018} reproduce spectra of spherical colloidal crystals (photonic balls) of 180--250~nm spheres from
ref.~\cite{Vogel2015}, measured through a microscope objective that collects only light reflected near normal to the
stacked (111) planes at the ball centre; the spectra match a 1D model of seven to nine (111) layers. They give the highest values ($\Cs = 57.6$, 59.0 and 50.8 for blue, green and red), which
are quoted in the main text. Because of their curvature, these spectra do not depend on the angle of incidence under the microscope, unlike
those of flat opals \cite{Vogel2015}. Neither paper states its reflectance standard in the main text, so these values are less certain than those of PGs
measured on an absolute scale. Both, however, measure the main Bragg reflection near normal incidence on the
close-packed layers, where opals reflect most strongly.

\begin{table}[tbp]
\centering\small
\caption{Measured photonic glasses (PGs) and references, colour computed by the same procedure. Shape-only \Cs: scale-free (defined above).}
\label{tab:lit}
\begin{tabular}{llcc}
\toprule
sample & colour & \Cs{} (absolute $R$) & shape-only \Cs\\
\midrule
Lee 2018 \cite{Lee2018}, SiO$_2$ + PEO PG & green & 23.5 & 31.5\\
Magkiriadou 2014 \cite{Magkiriadou2014}, PMMA + carbon black & blue & 20.9 & 29.7\\
Hwang 2021 \cite{Hwang2021}, PS + carbon black & blue & 20.5 & 23.0\\
Schertel 2019 \cite{Schertel2019}, PS & blue & 17.0 & 19.3\\
Iwata 2017 \cite{Iwata2017}, SiO$_2$ on black, specular excluded & violet & -- & 36.2\\
Park 2014 \cite{Park2014}, core--shell in capsules & green & -- & 32.8\\
Forster 2010 \cite{Forster2010}, bidisperse PS + carbon black & blue-green & -- & 14.2\\
opal films and photonic balls \cite{Lee2018,Goerlitzer2018} (see text) & & 41--59 & 40--57\\
\midrule
\Ag{} best blue scale (raw data) & violet-blue & 34.6 & 39.8\\
this work, Coulomb-arrested liquid, $\phi = 0.45$ & violet-blue & 52.5 & 55.0\\
this work, MRJ & blue & 31.4 & 33.9\\
\bottomrule
\end{tabular}
\end{table}

\paragraph{Beetle data.} The raw microspectrophotometer spectra of \Ag{} scales from the original study
\cite{Djeghdi2024} are normalised to a silver mirror. The published blue curve corresponds to the scale with
$\Cs = 34.6$, $\Ls = 41.3$ and $h = 278^\circ$, which peaks at 435~nm with $R = 0.33$. Other blue-violet scales give
$\Cs = 31.9$, 30.2, 26.1 and 24.4, and the median over 43 blue scales is 24.0.

\section{Volume-fraction optimisation}\label{sec:phi}
\begin{figure*}[tbp]
\centering
\includegraphics[width=\textwidth]{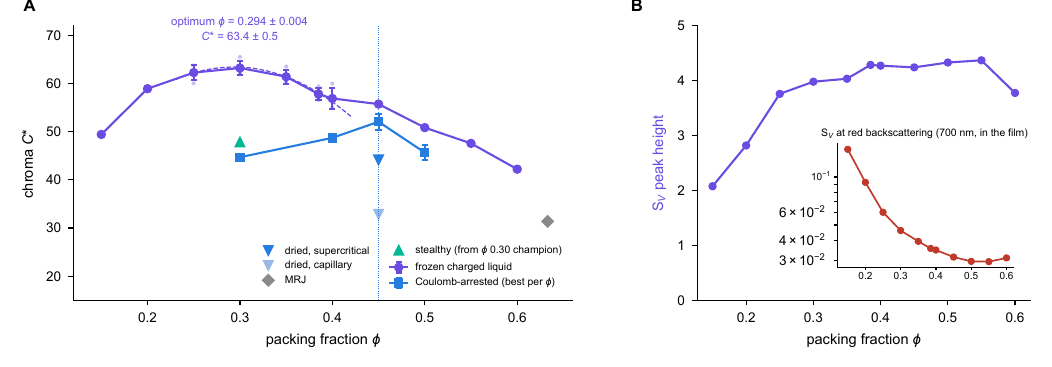}
\caption{Optimisation of the volume fraction. Hue-matched films (reflectance peak $\approx$430~nm), $\approx$2.7~\textmu m
thick, dispersive PS, light from air, ideal black backing (Tidy3D, polarisation averaged). (\emph{A}) \Cs{} of the
frozen charged liquid against $\phi$ (circles: mean $\pm$ s.d.\ of four realisations at $\phi = 0.25$--0.40, light
dots: single realisations; dashed: parabola fit, optimum $\phi = 0.294 \pm 0.004$), of the liquid arrested by
partner particles (squares; best arrest at each $\phi$, four realisations at 0.45 and 0.50), of the $\phi = 0.45$ arrested liquid
after drying, of the MRJ packing and of the stealthy packing derived from the $\phi = 0.30$ liquid. The dotted line
marks the use case, $\phi = 0.45$. (\emph{B}) Height of the first $\SV$ peak of the frozen liquid; inset: $\SV$ at the
backscattering wavevector of 700~nm light in the film.}
\label{fig:phi}
\end{figure*}

Charged liquids (Yukawa, $-20$~mV, Debye length 30~nm) were equilibrated by Monte Carlo at each $\phi$ and frozen. The
films were hue matched (main text, \emph{Methods}) and computed with Tidy3D (light from air, ideal black backing,
dispersive PS, polarisation averaged). Fig.~\ref{fig:phi} and Table~\ref{tab:phi} give \Cs{} and the height of the first
$\SV$ peak. A weighted parabola fitted to the data at $\phi = 0.15$--0.40 gives $\phi_\mathrm{opt} = 0.294 \pm 0.004$ and
$\Cs_\mathrm{max} = 63.4 \pm 0.5$ ($\chi^2 = 1.4$ for 4 degrees of freedom); the realisation means are weighted by their
standard errors, and single realisations by the mean single-realisation s.d.\ of 1.6. After 100\,000 Monte Carlo sweeps
at $\phi = 0.30$, 0.8\,\% of the spheres are crystal-like and the $\SV$ peak has grown from 3.98 to 4.38. The
production liquids (10\,000 sweeps) are therefore slightly under-equilibrated, which makes the results conservative.

Table~\ref{tab:phi_bg} shows why \Cs{} falls above $\phi \approx 0.35$ although the $\SV$ peak keeps rising. The
scattering mean free path $\ell_s = -t/\ln T_0$ follows from the collimated (zero-order) transmission $T_0$ and the film thickness $t = 2.7$~\textmu m. Above $\phi = 0.30$, $\ell_s$ at the reflectance peak grows and the
peak reflectance falls: the higher number density and the higher $\SV$ peak do not make up for the falling index contrast
between the spheres and the effective medium (Maxwell Garnett $n_\mathrm{eff} = 1.16$ at $\phi = 0.30$ and 1.30 at
0.55). The off-peak reflectance (600--780~nm) doubles, and \Ls{} rises from 34 to 38. About half of this increase is
specular, from the higher effective index at the film surfaces, and half is diffuse. At these wavelengths, $\ell_s$ is
40--150~\textmu m, much longer than $t$, so the diffuse light is scattered once rather than multiply.

\begin{table}[!htb]
\centering
\caption{Frozen charged liquid against volume fraction (Tidy3D, hue matched; $N$: number of realisations; $\SV$ peak: realisation s1; $d$: mean sphere diameter of the film).}\label{tab:phi}
\begin{tabular}{rrrrrrr}
\hline
$\phi$ & $N$ & \Cs{} & s.d. & $h$ ($^\circ$) & $\SV$ peak & $d$ (nm) \\
\hline
0.15 & 1 & 49.4 & -- & 286 & 2.08 & 152 \\
0.2 & 1 & 58.9 & -- & 292 & 2.82 & 165 \\
0.25 & 4 & 62.2 & 1.6 & 292 & 3.76 & 174 \\
0.3 & 4 & 63.2 & 1.5 & 293 & 3.98 & 179 \\
0.35 & 4 & 61.4 & 1.4 & 292 & 4.03 & 184 \\
0.385 & 4 & 57.8 & 1.3 & 290 & 4.28 & 187 \\
0.4 & 4 & 56.9 & 2.2 & 290 & 4.27 & 189 \\
0.45 & 1 & 55.7 & -- & 292 & 4.24 & 190 \\
0.5 & 1 & 50.8 & -- & 288 & 4.33 & 194 \\
0.55 & 1 & 47.6 & -- & 286 & 4.37 & 195 \\
0.6 & 1 & 42.2 & -- & 283 & 3.77 & 196 \\
\hline
\end{tabular}
\end{table}

\begin{table}[!htb]
\centering
\caption{Peak and background of the frozen charged liquid against volume fraction (Tidy3D, hue matched,
polarisation averaged, means over the realisations of Table~\ref{tab:phi}). $R_\mathrm{pk}$: peak reflectance;
$\ell_s$: scattering mean free path at the peak; $R_\mathrm{bg}$: mean reflectance at 600--780~nm and its specular and
diffuse parts.}\label{tab:phi_bg}
\begin{tabular}{rrrrrrrr}
\hline
$\phi$ & \Cs{} & \Ls{} & $R_\mathrm{pk}$ & $\ell_s$ (\textmu m) & $R_\mathrm{bg}$ & specular & diffuse \\
\hline
0.15 & 49.4 & 33.8 & 0.439 & 2.79 & 0.017 & 0.002 & 0.016 \\
0.2 & 58.9 & 34.3 & 0.491 & 2.34 & 0.022 & 0.003 & 0.018 \\
0.25 & 62.2 & 34.7 & 0.519 & 2.06 & 0.021 & 0.005 & 0.016 \\
0.3 & 63.2 & 34.3 & 0.507 & 2.11 & 0.022 & 0.005 & 0.016 \\
0.35 & 61.4 & 35.2 & 0.500 & 2.14 & 0.024 & 0.006 & 0.018 \\
0.385 & 57.8 & 35.2 & 0.480 & 2.19 & 0.025 & 0.006 & 0.019 \\
0.4 & 56.9 & 35.9 & 0.458 & 2.23 & 0.026 & 0.007 & 0.019 \\
0.45 & 55.7 & 35.3 & 0.469 & 2.22 & 0.030 & 0.009 & 0.021 \\
0.5 & 50.8 & 37.6 & 0.444 & 2.46 & 0.038 & 0.012 & 0.026 \\
0.55 & 47.6 & 37.9 & 0.401 & 2.78 & 0.041 & 0.015 & 0.026 \\
\hline
\end{tabular}
\end{table}

\section{Coulomb arrest at different volume fractions}\label{sec:locks}
The protocol is that of Section~\ref{sec:structgen}, with the partner diameter $d_p$ and surface potential $\psi_p$ varied. A pair
of PS spheres counts as bridged when a partner lies within a surface gap of 20~nm of both. Table~\ref{tab:locks}
summarises all arrest runs. At $\phi = 0.30$ (median PS surface gap 48~nm), every arrest lowers the $\SV$ peak, by 0.5
for the best variant and by up to 2 for small or strongly charged partners, because the partners pull the spheres
together. This damage appears within 300~ps (scaled time) of charging. At $\phi = 0.50$ (gap 12~nm), partners at $+20$ and $+40$~mV
do not percolate (largest clusters 2 and 71\,\%). At $\phi = 0.40$--0.45, partners with $d_p = 60$--70~nm at
$+40$~mV percolate (98--99\,\%) and leave $\SV$ unchanged, whereas $+80$~mV gives more bridges but lowers the peak and
\Cs.

\begin{table}[!htb]
\centering
\caption{Coulomb arrest by partner particles (PS spheres $-20$~mV, brush 10~nm, Debye length 30~nm). Bridges: bridged neighbours per PS
sphere; $Z_b < 3$: fraction of spheres with fewer than three bridges; cluster: largest bridged cluster; \Cs: Tidy3D,
hue matched, partners optically PS.}\label{tab:locks}
\begin{tabular}{rrrrrrrr}
\hline
$\phi$ & $d_p$ (nm) & $\psi_p$ (mV) & bridges & $Z_b<3$ & cluster & $\SV$ peak & \Cs \\
\hline
0.30 & 50 & 80 & 6.0 & 0.02 & 1.00 & 3.98$\to$1.98 & -- \\
0.30 & 70 & 40 & 4.9 & 0.09 & 1.00 & 3.98$\to$2.93 & -- \\
0.30 & 90 & 40 & 6.9 & 0.01 & 1.00 & 3.98$\to$3.52 & 44.7 \\
0.30 & 90 & 80 & 9.9 & 0.00 & 1.00 & 3.98$\to$3.07 & -- \\
0.40 & 50 & 40 & 4.2 & 0.19 & 0.99 & 4.27$\to$4.03 & -- \\
0.40 & 70 & 40 & 5.9 & 0.07 & 0.99 & 4.27$\to$4.30 & 48.7 \\
0.40 & 70 & 80 & 9.6 & 0.00 & 1.00 & 4.27$\to$3.97 & 42.6 \\
0.45 & 40 & 40 & 3.5 & 0.31 & 0.96 & 4.24$\to$4.23 & -- \\
0.45 & 60 & 40 & 5.4--5.5 & 0.10--0.11 & 0.98--0.99 & 4.28$\to$4.28$^a$ & $52.1 \pm 1.6^a$ \\
0.45 & 60 & 80 & 8.9 & 0.00 & 1.00 & 4.24$\to$4.12 & 48.6 \\
0.50 & 50 & 20 & 1.3 & 0.78 & 0.02 & 4.33$\to$4.08 & -- \\
0.50 & 50 & 40 & 2.6 & 0.52 & 0.71 & 4.33$\to$4.12 & -- \\
0.50 & 50 & 80$^b$ & 2.6 & -- & -- & 4.33$\to$4.02 & $45.6 \pm 1.5^a$ \\
\hline
\multicolumn{8}{l}{\footnotesize $^a$ four realisations. $^b$ one partner per PS sphere (first protocol).}
\end{tabular}
\end{table}

\section{Drying model}\label{sec:drying}
Drying of the arrested film was modelled in OpenMM without electrostatic and brush terms, since the solvent has gone.
Each partner is bonded to the PS spheres within a surface gap of 20~nm by harmonic bonds ($5~k_\mathrm{B}T$\,nm$^{-2}$) whose
rest length equals the dry gap, $g_\mathrm{dry} = 12$~nm (collapsed brushes, 6~nm per side). All pairs interact
through a stiff wall ($500~k_\mathrm{B}T$\,nm$^{-2}$) at $g_\mathrm{dry}$ and, optionally, a capillary attraction
$-\varepsilon_\mathrm{cap}(1 - g/g_\mathrm{cap})^2$ for surface gaps $g < g_\mathrm{cap} = 30$~nm. A Monte Carlo
barostat acts on the film normal only. After a FIRE pre-relaxation, 200\,000 Langevin steps (0.008~ps) were run.
Table~\ref{tab:drying} gives the results for the $\phi = 0.45$ arrested liquid (realisation s1).

\begin{table}[!htb]
\centering
\caption{Drying of the $\phi = 0.45$ arrested liquid (realisation s1; the mean wet $\SV$ peak of the four realisations is 4.28).}\label{tab:drying}
\begin{tabular}{lrrrr}
\hline
 & $z$ shrinkage & $\SV$ peak & $\SV(kd \le 4)$ & \Cs \\
\hline
wet & -- & 4.34 & 0.010 & 52.5 \\
dried, $\varepsilon_\mathrm{cap} = 0$ (supercritical) & $<0.2$\,\% & 4.03 & 0.024 & 44.2 \\
dried, $\varepsilon_\mathrm{cap} = 5~k_\mathrm{B}T$ & -- & 3.60 & 0.035 & -- \\
dried, $\varepsilon_\mathrm{cap} = 20~k_\mathrm{B}T$ (capillary) & 0.1\,\% & 3.34 & 0.063 & 32.9 \\
\hline
\end{tabular}
\end{table}

\section{UV arrest at \texorpdfstring{$\phi = 0.45$}{phi = 0.45}}\label{sec:uv}
Crosslinking all pairs with overlapping brushes (surface gap below twice the brush length) arrests the liquid only if the brushes
bridge the gaps. With 10~nm brushes at $\phi = 0.45$ there are only 1.0 crosslinks per sphere and the largest cluster
holds 1.5\,\% of the spheres. With 17.5~nm brushes (crosslink range 35~nm) there are 5.3 crosslinks per sphere and all
spheres belong to one network. After drying (dry gap 12~nm, capillary attraction 20~$k_\mathrm{B}T$) the film shrinks by
8.4\,\% along $z$ ($\phi = 0.49$), the $\SV$ peak falls to 3.32 (FWHM 1.00), and \Cs{} is 37.3 (hue matched, Tidy3D).

\section{Blue films: further results}
\begin{table}[!htb]
\centering\small
\caption{Coulomb-arrested liquid, $\phi = 0.45$ (realisation s1, $d = 190$~nm), dispersive PS, Tidy3D, polarisation
averaged, light from air, ideal black backing unless stated. The last two rows are separate structures with Gaussian
size distributions instead of the tri-modal one (s.d.\ 5.0\,\%), one realisation each.}
\label{tab:blue}
\begin{tabular}{lccccc}
\toprule
configuration & \Cs & \Ls & $h$ & peak, $R$ & \Cs{} diffuse only\\
\midrule
wet film & 52.5 & 36.3 & $290^\circ$ & 428~nm, 0.43 & 54.7\\
realisations s1--s4 & $52.1 \pm 1.6$ & $37.0 \pm 0.7$ & $289 \pm 2^\circ$ & $436 \pm 7$~nm, $0.43 \pm 0.01$ & $53.8 \pm 1.4$\\
backing $n = 1.5$ (black glass) & 41.7 & 41.2 & $289^\circ$ & 426~nm, 0.41 & 57.5\\
incidence 45\textdegree{} & 51.9 & 39.3 & $289^\circ$ & 435~nm, 0.46 & 55.8\\
supercritically dried & 44.2 & 41.6 & $287^\circ$ & 428~nm, 0.45 & 45.3\\
capillary dried & 32.9 & 49.1 & $279^\circ$ & 432~nm, 0.45 & 34.0\\
UV-arrested, dried & 37.3 & 40.2 & $282^\circ$ & 419~nm, 0.41 & 38.1\\
Gaussian sizes, s.d.\ 7.6\,\% & 47.1 & 38.5 & $285^\circ$ & 440~nm, 0.41 & 48.9\\
Gaussian sizes, s.d.\ 11.5\,\% & 37.5 & 41.0 & $273^\circ$ & 440~nm, 0.35 & 38.6\\
\bottomrule
\end{tabular}
\end{table}

\paragraph{Films viewed through glass.} In the Meep set-up (Fig.~\ref{fig:setup}A; 210~nm spheres, light from the
glass side), the MRJ
film gives $\Cs = 20.9$, within the range of the best measured PGs (Table~\ref{tab:lit}). This suggests that these PGs are
close to jammed.

\paragraph{Film thickness.} For the arrested liquid of the first protocol ($\phi = 0.50$, 194~nm spheres, no absorber;
Meep, light from the glass side), films of 1.0, 1.5, 2.0 and 3.7~\textmu m give $\Cs = 23.1$, 32.3, 36.0 and 37.6, and
\Ls{} rises from 46 to 51. The reflectance peak thus builds up over the first $\approx$2~\textmu m, beyond which \Cs{}
changes little. In a lossless film, the multiply scattered background is expected to grow further with thickness. An
absorber removes light that has travelled long, multiply scattered paths (Eq.~\ref{eq:law}), so that the reflectance
of an absorbing film depends less on its thickness. The thickness that maximises \Cs{} is therefore expected to depend
on the absorber loading. All other films in this work are 2.7--3.9~\textmu m thick (blue to red).

\paragraph{Backings.} A dense backing adds specular reflection, because the spheres touch a flat substrate only at points, which leaves a low-density layer at the interface. The
diffuse colour is not degraded: the diffuse part gives $\Cs = 55$ on the ideal black backing and 58 on black glass
(Table~\ref{tab:blue}).

\paragraph{Beetle tomogram in identical optics.} Both structures were computed with $n = 1.56$ and $d \approx 210$~nm,
as blocks of the tomogram size ($2.8\times1.9\times3.0$~\textmu m) with non-periodic edges, with light from air and an ideal black backing. The voxel tomogram (15~nm
voxels, $\phi = 0.485$ over the whole volume) gives $\Cs = 28.0$ ($h = 256^\circ$). A block of the Coulomb-arrested liquid ($\phi = 0.45$) of
the same size gives 32.2 ($h = 240^\circ$).

\begin{figure}[tbp]
\centering
\includegraphics[width=\linewidth]{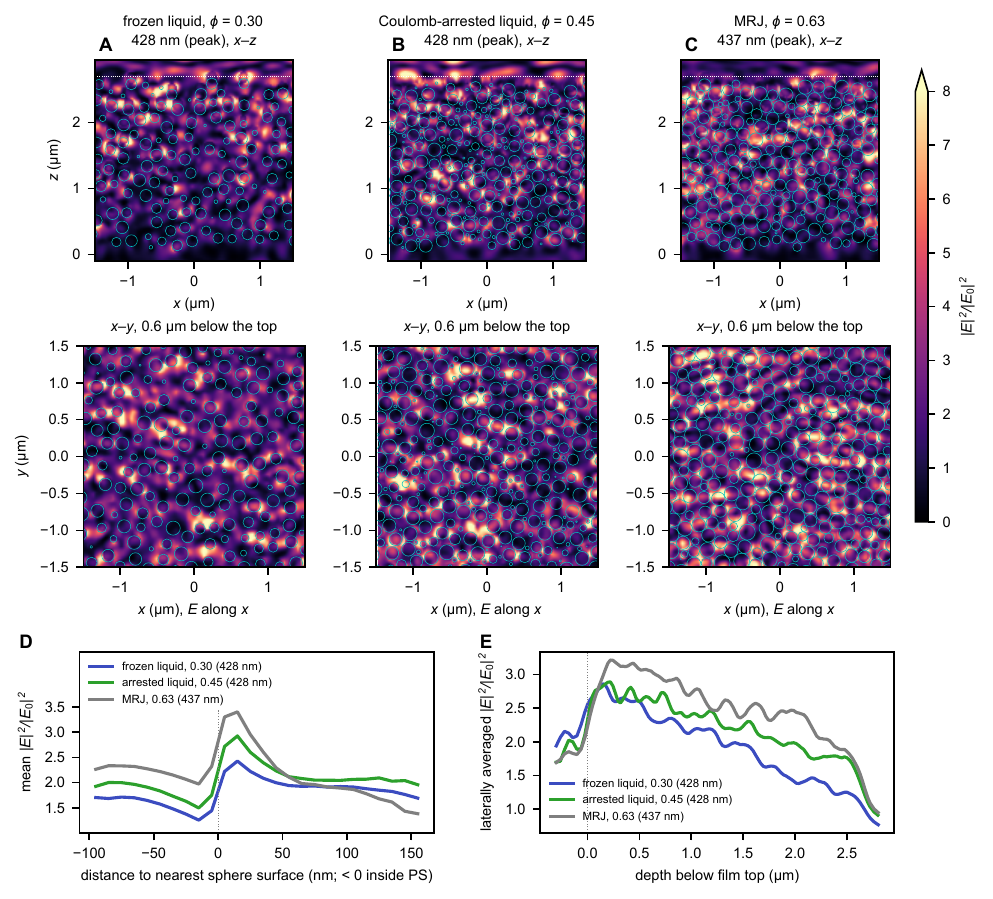}
\caption{Near fields at the reflectance peak ($x$ polarisation, $|E|^2$ normalised to the incident wave). (\emph{A})
Frozen liquid, $\phi = 0.30$; (\emph{B}) Coulomb-arrested liquid, $\phi = 0.45$; (\emph{C}) MRJ. Top: $x$--$z$ sections at $y = 0$
(light enters from the top; dotted line: film surface). Bottom: $x$--$y$ sections 0.6~\textmu m below the film surface.
Windows of $3\times3$~\textmu m of the periodic cells, with sphere outlines (cyan; partner particles included in
\emph{B}). (\emph{D}) Mean intensity against the distance to the nearest sphere surface (negative inside PS).
(\emph{E}) Laterally averaged intensity against depth.}
\label{fig:nearfield}
\end{figure}

\paragraph{Near fields (\texttt{nearfield\_compare.py}; Fig.~\ref{fig:nearfield}).} The three-dimensional electric
field was recorded with Tidy3D in the hue-matched films of the frozen liquid ($\phi = 0.30$), the arrested liquid
($\phi = 0.45$) and MRJ (reflectance peaks 428--437~nm; $x$ polarisation, light from air, ideal black backing, field sampled
every second grid cell). Intensities are normalised to the incident wave, obtained from the specular (zero-order)
transmitted field below the film. At the reflectance peak the intensity is concentrated in the air just outside the
spheres (maximum 10--20~nm from the surface) and preferentially along the field direction, as expected for the dipolar
near fields of the individual spheres; inside the spheres it is 0.64--0.71 of that in the air. Hot spots of neighbouring spheres link into short chains along the field direction (intensity correlated over
$\approx$1.5 sphere diameters along $E$, against less than one diameter across it), as expected for coupled dipoles; no
longer-range modes are seen. The structures differ in
how deep the light at the reflectance peak penetrates. In the frozen liquid the laterally averaged intensity falls by a factor of 2.0
from the top to the bottom quarter of the film, against 1.6 in the arrested liquid and 1.5 in MRJ, and the mean intensity in the
film rises from 1.95 (frozen liquid) to 2.24 (arrested liquid) and 2.54 (MRJ). The strongly correlated liquid thus returns the light at the
reflectance peak within the first micrometre, whereas the denser packings hold more of it in multiply scattered, laterally
propagating waves: at mid-depth, 47, 52 and 60\,\% of the field energy (frozen liquid, arrested liquid, MRJ) has in-plane wavevectors
between $k_0$ and $1.45\,k_0$, i.e.\ is trapped in the film by total internal reflection. This is consistent with
the peak reflectance falling from 0.52 to 0.44 and 0.41 ($x$ polarisation). In MRJ, 14\,\% of the brightest 1\,\% of the voxels lie inside
the spheres, and the hot spots sit in the narrow gaps between touching spheres (median distance 8~nm from a surface,
against 12~nm in the arrested and 19~nm in the frozen liquid).

\section{Red films}\label{sec:red}
\paragraph{Structure factor at the red backscattering wavevector.} The inset of main-text Fig.~2B shows $\SV(k)$ of the
four structures on a logarithmic scale, with the backscattering wavevector of 700~nm light in each hue-matched film
(Table~\ref{tab:sv}). There the stealthy packing is about 40 times lower than the two liquids (0.001 against 0.035--0.046)
and MRJ is highest (0.073).

\paragraph{Absorption law.} For dyed 281~nm films of the first protocol ($\phi = 0.50$; Disperse Red 1, DR1, $k_\mathrm{max} = 0.01$--0.06), the reflectance follows
\begin{equation}
R(\lambda) = R_\mathrm{ll}(\lambda)\exp\!\left(-\sqrt{\alpha L_p}\right), \qquad \alpha = 4\pi k/\lambda,
\label{eq:law}
\end{equation}
with $R_\mathrm{ll}$ the reflectance of the same film without absorber and $L_p = 5.0$~\textmu m (rms deviation in $R$ of 0.04 over all runs). In the offline size scan (Section~\ref{sec:green}), $L_p$ is scaled with $d$. The law neglects
the index change of the absorber, which raises \Cs{} by 3--6 units in FDTD. The DR1 films are magenta rather than red ($h = 341$--$359^\circ$, $\Cs = 32$--36; $x$ polarisation): the broad band removes the green but leaves the short-wavelength reflectance (peak at 402~nm).

\paragraph{Split runs.} Pole models cannot reproduce a sharp absorption edge without spurious loss. Each absorbing
medium was therefore first tested on a flat slab against the transfer-matrix result (\texttt{tidy3d\_slab\_test.py}),
and the spectrum of each film was computed in two runs: an absorbing run below the edge (CdSSe: 400--590~nm, 4 poles,
$|\Delta k| \le 0.001$; PR~254: 400--600~nm, 6 poles, $|\Delta k| \le 0.0013$) and a lossless run above it that keeps
the Kramers--Kronig index change of the absorber (CdSSe: 540--800~nm; PR~254: 575--800~nm). In the overlap,
Eq.~\ref{eq:law} calibrates $L_p$ (CdSSe: 7.2 and 7.0~\textmu m for $x$ and $y$; PR~254: 5.8 and 5.6~\textmu m), which
is then used to add the weak red-side absorption to the lossless run. Both media passed the slab test, with the
absorption within 0.003--0.017 of the exact value and $A < 0.001$ for the lossless medium.

\paragraph{CdS$_{0.7}$Se$_{0.3}$.} No optical constants measured on CdSSe nanocrystals were used; the medium is a model
built in three steps. First, the CdS optical constants are those of an RF-sputtered CdS film on glass, obtained by
variable-angle ellipsometry (multi-oscillator fit, 300--1500~nm) \cite{Treharne2011}. Second, the alloy is described by
shifting the CdS spectrum rigidly in photon energy by $E_g(x) - E_g(0)$, with $E_g(x) = 2.42(1-x) + 1.74x - 0.3x(1-x)$~eV,
i.e.\ by $-0.27$~eV to 2.15~eV for $x = 0.3$. The end-member values are the room-temperature bulk gaps of CdS and CdSe
\cite{Madelung2004}, and the bowing parameter of 0.3~eV agrees with the 0.29~eV measured on homogeneously alloyed CdS$_{1-x}$Se$_x$ nanocrystals \cite{Swafford2006}. Third, 15~vol\,\% CdSSe is mixed with PS (Sellmeier) by Maxwell Garnett \cite{MaxwellGarnett1904}. The model neglects quantum confinement, which is valid for nanocrystals well
above the exciton Bohr radius of a few nanometres (smaller crystals have a size-dependent, larger gap
\cite{Swafford2006}). It also neglects the alloy-disorder broadening of the edge, the higher refractive index of the
Se-containing alloy (the rigid shift keeps the index shape of CdS), and the differences between a sputtered film and
colloidal nanocrystals (surfaces, ligands, crystal phase). A spectrum measured on the nanocrystals actually used should
replace it. The resulting medium has $k_\mathrm{eff} = 0.036$ at 400--550~nm, $7\times10^{-4}$ at 600~nm and
$< 4\times10^{-5}$ above 620~nm, and its index exceeds that of PS by 0.10--0.14. The Coulomb-arrested liquid at $\phi = 0.45$ with
$d = 259$~nm gives $\Cs = 47.1$, $\Ls = 42.7$ and $h = 22^\circ$, with a peak at 627~nm ($R = 0.40$).

\paragraph{PR~254.} The spectral shape is taken from a digitised colour-filter transmittance \cite{Jeong2009}, with
an edge at $\approx$590~nm, a saturated band at 440--572~nm and a violet leak at 400~nm. The absolute scale is set by
$k_\mathrm{band} = 0.05$. Above 600~nm, the shape is taken from two published diffuse-reflectance spectra of a PR~254
paint (Kremer 23180; 350--950 and 200--1250~nm) \cite{CHSOS_PR254}, which were digitised and converted with the
Kubelka--Munk function $F(R) = (1-R)^2/2R$ after scaling the non-absorbing plateau ($\lambda > 700$~nm) to
$R_\infty = 0.8$--0.95. Above the edge, the absorption falls off with a decay length of 9.5~nm (8--11~nm for both
spectra and all $R_\infty$). The weak deficit of the colour-filter transmittance at 600--650~nm is therefore due to
scattering by the pigment particles, not to absorption. In the saturated band, the data give only a lower bound, and $k$ is set to $k_\mathrm{band}$. The
Kramers--Kronig index change is $-0.02$ in the blue and $+0.065$ at 580~nm; the background index of the pigment itself
is not included. The arrested liquid at $\phi = 0.45$ with $d = 264$~nm (main text) gives $\Cs = 51.9$,
$\Ls = 37.7$ and $h = 28^\circ$ in FDTD; the offline model gives 52.4. An absorbing tail fitted to the transmittance
deficit (27~nm decay), which the reflectance spectra rule out, would lower \Cs{} to 49.7.

\paragraph{Ideal edge absorber.} This model medium has $k = 0.05$ below 580~nm and is lossless PS above. It was
computed with the same split-run scheme, with an absorbing run at 400--610~nm (pole-fitted medium) and a lossless run at 610--800~nm, concatenated at 610~nm without the absorption law. The Coulomb-arrested liquid at $\phi = 0.45$ with $d = 275$~nm gives $\Cs = 53.4$, $\Ls = 32.7$ and
$h = 15^\circ$ ($x$ polarisation), with a peak at 625~nm. Because the pole model absorbs up to 610~nm, the effective
edge lies at $\approx$605~nm (dash-dot line in main-text Fig.~5A).

\begin{figure*}[tbp]
\centering
\includegraphics[width=\textwidth]{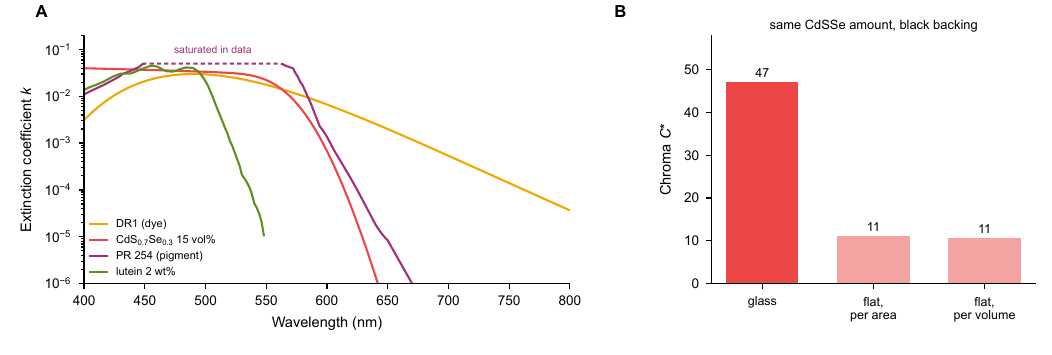}
\caption{Absorbers studied. (\emph{A}) Extinction coefficient of the sphere material:
Disperse Red 1 (Gaussian band, $k_\mathrm{max} = 0.03$), CdS$_{0.7}$Se$_{0.3}$ nanocrystals at 15~vol\,\% (modelled:
shifted CdS optical constants, Maxwell Garnett; see ``CdS$_{0.7}$Se$_{0.3}$'' above), Pigment Red 254
($k_\mathrm{band} = 0.05$; dashed where the source transmittance is saturated), and lutein (2~wt\,\% in PS, olive-oil spectrum of ref.~\cite{Bernstein2010}).
(\emph{B}) \Cs{} of the CdSSe PG against flat PS films with the same amount of CdSSe per area or per volume
(transfer matrix, ideal black backing).}
\label{fig:absorb}
\end{figure*}

\paragraph{Flat-film control (Fig.~\ref{fig:absorb}B).} The CdSSe PG ($\phi = 0.45$, $d = 259$~nm, spheres and
partners doped) has a solid fraction of 0.432 over a thickness of 3.68~\textmu m. Flat PS films containing the same
amount of CdSSe, either per area (1.59~\textmu m, 15~vol\,\%) or per volume (3.68~\textmu m, 6.5~vol\,\%), were
computed by the transfer-matrix method and averaged over the fringes. On black, they give $\Cs = 11.1$ and 10.7
($h \approx 41^\circ$, brown); on a white diffuse backing ($R = 0.9$), they give 76 and 79 ($h = 47$--$48^\circ$,
orange).

\paragraph{Other absorbers.} Two further dyes were screened offline with Eq.~\ref{eq:law}. $\beta$-Carotene (edge at
$\approx$530~nm) gives saturated orange but not red, consistent with FDTD of $\beta$-carotene-loaded PS \cite{Sai2023},
and Macrolex Red EG (Solvent Red 135; edge at $\approx$560~nm) gives red only at loadings of about 10~wt\,\%, above those
typical of solvent dyes in PS.

\begin{table}[!htb]
\centering\small
\caption{Films compared with the literature. Purity as defined in ref.~\cite{Jacucci2020}. For Jeon 2026 (Au@SiO$_2$), the values from the spectra are given with the plot axis and with the curve minimum taken as $R = 0$.}
\label{tab:red}
\begin{tabular}{llcccc}
\toprule
system & method & $x, y$ & purity & \Ls & \Cs\\
\midrule
Jacucci 2020, direct & 2D FDTD, no absorber & 0.321, 0.324 & 0.03 & -- & --\\
Jacucci 2020, low $\Delta n$ & 2D FDTD, no absorber & 0.375, 0.256 & 0.29 & -- & --\\
Jacucci 2020, combined (best) & 2D FDTD, no absorber & 0.508, 0.398 & 0.63 & -- & --\\
Jeon 2026, red, as plotted & expt. & 0.619, 0.290 & 0.94 & -- & --\\
Jeon 2026, red, from its spectrum & digitised & 0.411, 0.301; 0.497, 0.276 & 0.31; 0.59 & -- & --\\
Jeon 2026, green, as plotted & expt. & 0.349, 0.530 & 0.75 & -- & --\\
Jeon 2026, green, from its spectrum & digitised & 0.300, 0.337; 0.239, 0.376 & 0.06; 0.32 & -- & --\\
Jeon 2026, blue, as plotted & expt. & 0.244, 0.106 & 0.74 & -- & --\\
Jeon 2026, blue, from its spectrum & digitised & 0.268, 0.230; 0.208, 0.097 & 0.35; 0.81 & -- & --\\
this work, CdSSe & 3D FDTD & 0.487, 0.317 & 0.53 & 43 & 47\\
this work, PR~254$^a$ & 3D FDTD & 0.532, 0.326 & 0.67 & 38 & 52\\
this work, ideal edge ($x$ pol.) & 3D FDTD & 0.529, 0.288 & 0.67 & 33 & 53\\
\bottomrule
\end{tabular}

\smallskip{\footnotesize $^a$ An absorbing red tail, ruled out by the reflectance spectra, would give a purity of 0.65 and $\Cs = 50$ (Section~\ref{sec:red}).}
\end{table}

\section{Green PG and size optimisation of the absorbing PGs}\label{sec:green}
\begin{figure}[tbp]
\centering
\includegraphics[width=0.75\linewidth]{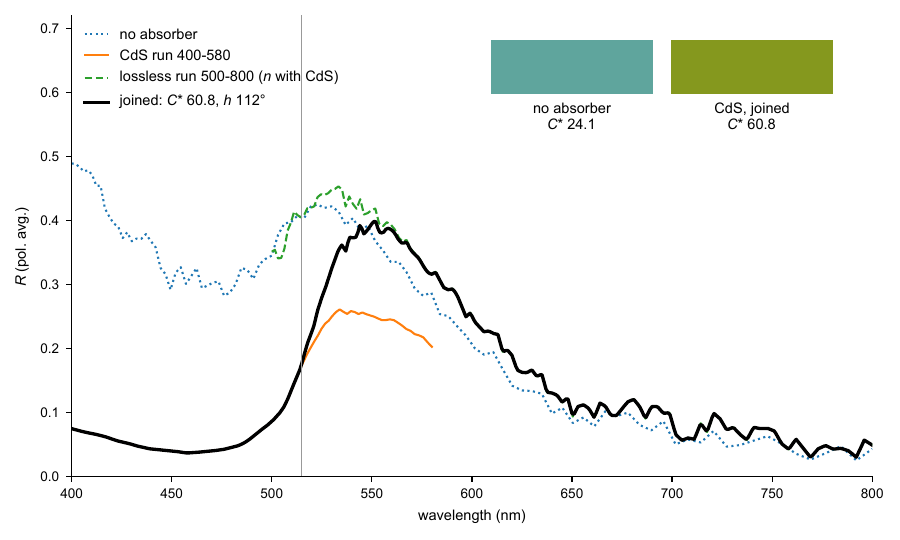}
\caption{Green PG (CdS, 15~vol\,\%, $d = 228$~nm): absorbing run, lossless run with the Kramers--Kronig index of the doped
spheres, joined spectrum (join at 515~nm, vertical line), and the same structure without absorber
($d = 235$~nm), with the rendered colours.}\label{fig:greenjoin}
\end{figure}

CdS nanocrystals (15~vol\,\% in PS, Maxwell Garnett; optical constants of ref.~\cite{Treharne2011}, $x = 0$ in the CdSSe
model) were described by a five-pole fit for the absorbing run (400--580~nm; maximum errors $10^{-4}$ in $n$ and $k$)
and by PS with lossless Lorentz poles reproducing $n$ for the lossless run (500--800~nm). Flat-slab tests (3.3~\textmu m)
agree with transfer-matrix results below 520~nm; above 535~nm the absorbing medium shows 1--2\,\% spurious absorption,
which the multiply scattering film amplifies (the ratio of absorbing to lossless reflectance levels off at 0.6 where
the real CdS $k < 10^{-4}$; Fig.~\ref{fig:greenjoin}). The two runs were therefore joined at 515~nm, with $L_p$ fitted
on 500--515~nm, where the real absorption dominates ($L_p = 5.1$--5.2~\textmu m). \Cs{} changes by less than 3 units
for $L_p = 4$--10~\textmu m (58.6--61.5).

Lutein (2~wt\,\% in PS; absorption spectrum in olive oil
\cite{Bernstein2010}, digitised and scaled to the peak specific absorption of ref.~\cite{Zscheile1942};
\texttt{lutein.py}) was treated in the same way. The sphere material
is PS plus the lutein absorption and its Kramers--Kronig index change ($\Delta n$ up to $+0.045$ near the edge, $\approx$500~nm),
fitted with six poles for the absorbing run (400--560~nm; maximum errors $5\times10^{-4}$ in $n$ and $k$) and with lossless
Lorentz poles for the lossless run (500--800~nm), $d = 240$~nm. The absorbing run shows the same spurious loss as for
CdS ($1 - R - T = 0.37$--0.39 at 550--560~nm, where the fitted $k < 4\times10^{-5}$), so the runs were joined at 510~nm,
with $L_p$ fitted on 495--510~nm ($L_p = 5.4$--5.5~\textmu m). Averaged over both
polarisations, the film gives $\Cs = 67.8$, $\Ls = 60.7$ and $h = 110^\circ$, with a peak at 548~nm. Fitting windows
between 490 and 515~nm give 66.8--68.6, and $L_p = 4$--12~\textmu m gives 66.0--68.4. The offline model had predicted
66.6 at $h = 110^\circ$.

\begin{figure}[tbp]
\centering
\includegraphics[width=0.6\linewidth]{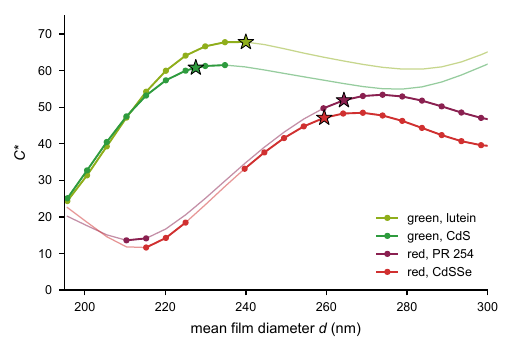}
\caption{Offline size scan of the absorbing PGs (lines; bold inside the hue window), each shifted by a constant ($\le 1.3$
units of \Cs{}) to pass through the FDTD result at the size used (stars).}\label{fig:sizescan}
\end{figure}

The sphere sizes of the green and red PGs were screened offline with the absorption law: the lossless
reflectance of the arrested liquid was expressed in the reduced variable $\lambda/(n_\mathrm{eff} d)$, with $n_\mathrm{eff}$
of the doped spheres; the absorber was applied with $L_p$ scaled with $d$; and the surface reflection of the strongly
absorbing spheres in the absorption band, calibrated as the difference between FDTD and the absorption law at the
computed size, was added unchanged. Calibrated in this way, the model reproduces the four FDTD results within 1.5 units
of \Cs{} and 3$^\circ$ in hue. The optima are flat (Fig.~\ref{fig:sizescan}): the sizes used are within $\approx$1.5
units of the optimum within the hue windows (green $105$--$150^\circ$, red $\le 30^\circ$).

\section{Limitations of the simulations}\label{sec:limits}
Drying is modelled coarsely, without sintering or brush collapse beyond the dry-brush gap, and the capillary attraction
is a single parameter. The optical cells are 2.9--5.2~\textmu m wide with periodic boundaries (except the tomogram comparison). The
absorber models rely on digitised or modelled optical constants: for CdS, measured CdS data, and for CdS$_{0.7}$Se$_{0.3}$, the same data shifted to the alloy band gap, both without quantum confinement or alloy broadening; for lutein, a spectrum in oil digitised from a figure and scaled to a solution value; for PR~254, digitised transmittance and diffuse-reflectance spectra. The nanocrystal loadings (15~vol\,\%) are high for polymer colloids;
lutein needs only 2~wt\,\% but photo-oxidises. The spectra of absorbing films are assembled from absorbing and lossless
runs joined with a calibrated absorption law (Section~\ref{sec:red}); those of the ideal edge absorber are concatenated without it.

\section{Use of AI}\label{sec:ai}
This section was drafted by Claude from the complete transcripts of the Claude Code sessions (10--29 December 2026) and checked and edited by U.~Steiner. It covers the work that enters the manuscript. Routes that were explored but not used (a PS network with a sacrificial PMMA phase, assembly on a flat substrate, a tetrahedral network, Monte Carlo simulations of $10^5$--$10^6$ particles with the PACS (polymer-attenuated Coulombic self-assembly) potential and network metrics of the pore space) are not included.

\paragraph{Tools.} Claude (Anthropic), model Claude Opus 5.5, was used through Claude Code as an agent on U.~Steiner's laptop, with access to the project folder, a shell, the local simulation environments (PACSim/OpenMM, Meep, Tidy3D) and the web. Claudeleaf was used to compile and edit the manuscript on Overleaf. PACSim \cite{Hollmer2026} and the other open-source packages are third-party software.

\paragraph{What U.~Steiner did.}
\begin{itemize}
\item \emph{Concept.} Proposed oppositely charged, brush-stabilised spheres as the means to structure the assembly
  and to arrest it, with the large spheres forming a percolating amorphous network; proposed UV crosslinking of the
  brushes as an alternative arrest.
\item \emph{Research questions.}
  \begin{itemize}
  \item Which structure gives the strongest colour, whether MRJ is the limit, and whether a lower volume fraction
  improves it.
  \item Whether the structures are (stealthy) hyperuniform; a stealthy packing derived from the best $\phi = 0.30$ liquid.
  \item The link to \Ag{} and the comparison with measured PGs.
  \item The volume-fraction scan, its statistics and the parabolic fit.
  \item How close to the optimum an arrested and dried film can come, and the arrest of the charged liquid by oppositely
  charged partner particles.
  \item Red and green PGs, non-toxic absorbers, and the size optimisation of the absorbing PGs.
  \item The near fields as the physical basis.
  \end{itemize}
\item \emph{Framing and choices.} Defined the framing of the manuscript: a bio-inspired PG with \Ag{} as the
  benchmark, compared with opals; quantum dots as the obvious absorbers because of their sharp edges, and non-toxic
  dyes as alternatives. Chose the arrested liquid at $\phi = 0.45$ with partners at $+40$~mV as the use case, and the
  three comparison structures. Asked for the flat-film control, the comparison with red PGs
  \cite{Jacucci2020,Jeon2026}, the sketches of the FDTD set-ups and the interactive 3D views. Chose Tidy3D and the
  journal, rewrote the introduction and substantially edited the text throughout.
\item \emph{Data.}
  \begin{itemize}
  \item The \Ag{} raw-data archive and its identification.
  \item The sources of the PR~254 and lutein spectra (and of the $\beta$-carotene and Macrolex Red spectra).
  \item The full texts of paywalled papers.
  \end{itemize}
\item \emph{Decisions and review.} Initiated and approved all simulations and every software installation, and reviewed all Claude output, results, figures and text throughout. Found numerous errors and inconsistencies, some of which are listed
  below. Checked independently: the chroma of the key spectra, recomputed with independent software
  (colour-science); the structures, inspected in OVITO; several FDTD set-ups and their results, inspected in the Tidy3D web
  interface; all quoted values against the cited sources; the digitised literature spectra against the original
  figures; the beetle numbers against the raw-data archive; the physical realism of the simulation parameters; and all
  figures, reproduced from the public repository on a separate computer.
\end{itemize}

\paragraph{What Claude did.}
\begin{itemize}
\item \emph{Code.} Wrote all project code:
  \begin{itemize}
  \item the structure generators (MRJ, stealthy, charged-liquid Monte Carlo);
  \item the PACSim set-ups of the partner arrest, and the UV-crosslinking and drying models;
  \item the Meep and Tidy3D drivers, the split-run method and the absorber models;
  \item the colour calculation and the structure metrics;
  \item the literature digitisation, the figure scripts, the interactive 3D views and the code release.
  \end{itemize}
\item \emph{Simulations.} Ran and analysed all Monte Carlo, MD and FDTD simulations, and digitised 107 literature
  spectra.
\item \emph{Proposals adopted in the paper.}
  \begin{itemize}
  \item Proposed the frozen charged liquid as the target structure and optimised it, and implemented and optimised its arrest by small partner
  particles in the interstices (partner size, number and charge).
  \item $\SV$ at the red backscattering wavevector as a diagnostic.
  \item Hue matching, the free-surface/black-backing geometry and the control calculations (dispersity, angle,
  realisations, backings, voxel tomogram).
  \item The drying model and the comparison of supercritical and capillary drying.
  \item The diffusive absorption law, the sharp-edge criterion and the split-run FDTD method; CdSSe and CdS as absorbers and lutein as a non-toxic green absorber, prompted by U.~Steiner.
  \end{itemize}
\item \emph{Writing.} Wrote the first drafts of the manuscript, the SI, the arXiv version, the figures and their captions, and assembled
  the bibliography (checked against PubMed and arXiv where possible).
\end{itemize}

\paragraph{Errors made by Claude and corrected before this draft.}
\begin{itemize}
\item The claim in the first draft that $\phi \approx 0.50$ is optimal; the controlled volume-fraction scan asked for
  by U.~Steiner placed the optimum at $\phi \approx 0.30$.
\item Packings described as stealthy hyperuniform that were not (found by U.~Steiner).
\item An unphysical PR~254 extinction spectrum (found by U.~Steiner), replaced by one derived from published
  reflectance data.
\item An energy-violating optics option (runs excluded, option fixed).
\item Unwrapped coordinates in the structure-factor code.
\item An analytic CIE fit, replaced by tabulated functions with all values recomputed ($\le 1.2$ in \Cs).
\item A wrong description of the colour-purity normalisation in the SI (red instead of blue sRGB primary for blue films; the values were correct).
\item A misattributed literature source.
\item A too-strict contact criterion in the analysis of the arrested liquid.
\item Incomplete reference metadata.
\item Numerous inconsistencies in the manuscript and SI.
\end{itemize}

\paragraph{Responsibility.} No experiments were done in this work. Claude is not an author. The author takes full
responsibility for the content of the article.

\section{Code and data}\label{sec:code}
\paragraph{Availability.} All scripts, figure scripts and the data the figures need are available at
\url{https://github.com/UlliSteiner/sparse-photonic-glasses} (archived on Zenodo, DOI 10.5281/zenodo.25585127). All
structures (GSD files), spectra with their FDTD run definitions, the near-field monitors and Dataset S1 are deposited on
Zenodo (DOI 10.5281/zenodo.25585184). PACSim is available at \url{https://github.com/hocky-research-group/PACSim}.

\bibliography{refs}